# Automated crystal orientation tomography reveals buried grains and 3D twin architectures in dense polycrystals

**H. Shahhuseynov[1,†], S. You[1,†], M. Wu[1,*], N. Palatkin[1], S. Shao[1], B. Apeleo Zubiri[1], J. Will[1], B. Poths[2], J. Seltsam[2], P. Felfer[2], E. Spiecker[1], P. M. Pelz[1,*]**

[1] Institute of Micro- and Nanostructure Research (IMN) and Center for Nanoanalysis and Electron Microscopy (CENEM), Department of Materials Science and Engineering, Friedrich-Alexander-Universität Erlangen-Nürnberg (FAU), Cauerstraße 3, 91058 Erlangen, Germany

[2] Chair of General Materials Properties (WW1), Department of Materials Science and Engineering, Friedrich-Alexander-Universität Erlangen-Nürnberg (FAU), Martensstraße 5, 91058 Erlangen, Germany

[†] These authors contributed equally: H. Shahhuseynov, S. You.

**Correspondence:** M. Wu (mingjian.wu@fau.de; ORCID: 0000-0003-2113-0245)

**Correspondence:** P. M. Pelz (philipp.pelz@fau.de; ORCID: 0000-0002-8009-4515)

**ORCID iDs:** H. Shahhuseynov 0009-0006-2852-9864; S. You 0009-0008-0739-9903; N. Palatkin 0009-0009-1086-800X; S. Shao 0000-0003-0078-1938; B. Apeleo Zubiri 0000-0003-0498-7271; J. Will 0000-0003-0326-9913; B. Poths 0009-0008-5640-4828; J. Seltsam 0009-0002-3323-990X; P. Felfer 0000-0002-2338-1016; E. Spiecker 0000-0002-2723-5227.

The mechanical and transport properties of polycrystals depend on three-dimensional nanoscale grain and boundary geometry. Automated crystal orientation mapping (ACOM) in four-dimensional scanning transmission electron microscopy (4D-STEM) indexes crystals at nanometre resolution, yet each scan projects overlapping grains onto a plane. Existing tomographic extensions track grains in two-dimensional maps before reconstructing them separately, losing grains and adding stray domains when crystals overlap. Here we show that ACOM tomography recovers three-dimensional orientations and grain-boundary planes directly from 4D-STEM tilt series. Locating orientations globally before refining grain shapes against raw diffraction patterns yields 84–95% accuracy, 3–5° boundary-plane error, and complete buried-grain recovery in dense dynamical simulations of α-Ti and Ni–W, versus 57–78% for top-1 two-dimensional tracking. Experimentally, ACOM tomography places most of the 7.36° fivefold deficit of a Cu nanotetrahedron at its three outer wedge seams, and recovers 12 buried grains and single-plane twin lamellae in a 240-nm stainless-steel needle tip.

Microstructure-sensitive models of plasticity, grain growth, catalysis, and solute transport require three-dimensional grain topologies and five-parameter grain-boundary character distributions, which combine lattice misorientation with the inclination of each interface plane. Transmission electron microscopy (TEM) has mapped these distributions in gold nanoparticles,[1] tracked *in situ* grain rotations in deformed nickel,[2] and correlated grain-boundary planes with solute segregation alongside atom probe tomography (APT).[3] Extending such measurements to smaller grains, thinner twin lamellae, and limited tilt ranges requires reconstructing orientations directly from overlapping diffraction patterns.

In automated crystal orientation mapping (ACOM), a nanobeam or precessed probe scans the specimen and matches patterns against kinematic templates at nanometre resolution.[4] Precession integrates reflections through the Bragg condition and improves indexing, though dynamical scattering still perturbs intensities.[5,6] Pixelated detectors record nanobeam electron diffraction (NBED) as four-dimensional scanning transmission electron microscopy (4D-STEM) datasets,[7–9] where sparse peak correlation,[9] iterative multi-indexing,[10] and coarse depth ordering[11] extend single-view indexing yet leave three-dimensional geometry undetermined.

Existing 3D electron strategies include dark-field conical-scanning tomography,[12,13] neural layer retrieval from convergent-beam diffraction,[14] and scanning precession electron diffraction (SPED) tomography via factorized components,[15] pre-indexed updates,[16] or per-grain simultaneous iterative reconstruction (SIRT) of tracked 2D virtual dark-field projections.[17,18] That route resolved dual-phase microstructures[17] and five-parameter grain-boundary distributions in nanocrystalline Ni–W,[3,19] yet reconstructing grains directly from the raw diffraction series, without two-dimensional grain tracking, remains an open volumetric inverse problem whenever Bragg reflections overlap along the beam.

Synchrotron X-ray diffraction formulates this inverse problem in six-dimensional real–orientation space,[20] solved by algebraic, completeness, discrete, texture, and gradient methods.[21–29] For electrons, these kinematic solvers break down, because strong dynamical intensity oscillations, finite probe convergence, and the nonlinear dependence of diffracted intensity on coherent crystal thickness act along every beam column. Concurrent electron work formulates voxel-wise diffraction tomography with a differentiable multislice model[30] or fits neural structure-factor fields to 4D-STEM tilt series,[31] but has not yet reported reconstructions of experimental NBED tilt series.

Here we introduce ACOM tomography, which assigns one orientation and crystallinity weight per voxel directly from 4D-STEM tilt series by locating candidate orientations globally before refining grain shapes against raw patterns (Fig. 1). On dense simulated hcp α-Ti and fcc Ni–W polycrystals it outperforms two-dimensional ACOM with per-grain SIRT. Experimentally, it resolves the twin architecture and generation-ordered fivefold closure-deficit partition across all three $\langle 110 \rangle$ edges of a Cu nanotetrahedron, and recovers 12 buried grains and single-plane twin lamellae inside a 316L stainless-steel needle tip up to 240 nm thick.

## Results

### Four-stage volumetric reconstruction

ACOM tomography operates on an NBED tilt series across $T$ goniometer tilts $\theta_t$ and $S$ scan positions $\boldsymbol{r}_s$ (Fig. 1 a). Flipping one voxel inside a thick crystal changes diffracted intensities nonlinearly through the column’s coherent thickness (Methods), stalling greedy voxel updates. We therefore decouple global orientation localization from local refinement in four stages (Fig. 1 b–e; Methods), after calibrating the detector geometry and excitation width $\sigma_0$ from the raw frames. Stage 1 corrects per-tilt scan drift from virtual-detector projections and reconstructs the specimen support $\mathcal{M}$ by regularized linear tomography (Fig. 1 b). Stage 2 scores each pattern against $K$ uniformly sampled fundamental-zone templates and back-projects votes along every ray (Fig. 1 c).

Stage 3A locates where each candidate must be present along intersecting rays to explain observed Bragg spot positions as one convex problem across all tilts (down-weighting intergranular double diffraction in few-grain volumes) and segments domains by an isotropic graph cut that avoids staircasing on inclined boundaries (Fig. 1 d; Supplementary Note 1, Supplementary Fig. 1). Stage 3B, label-constrained refinement (LCR), optimizes domain orientations and boundaries against raw patterns via a differentiable quasi-dynamical column model. Stage 4 tests every domain without ground truth: pattern fit must worsen under removal (domain-off) or neighbour substitution (domain-swap), and twin fractions are benchmarked against random pairs (Fig. 1 e; Methods). Baselines without Stage 3A, *baseline LCR* (random voting, kinematic) and *enhanced LCR* (upgraded voting and forward model), isolate its gain (Supplementary Table 1).

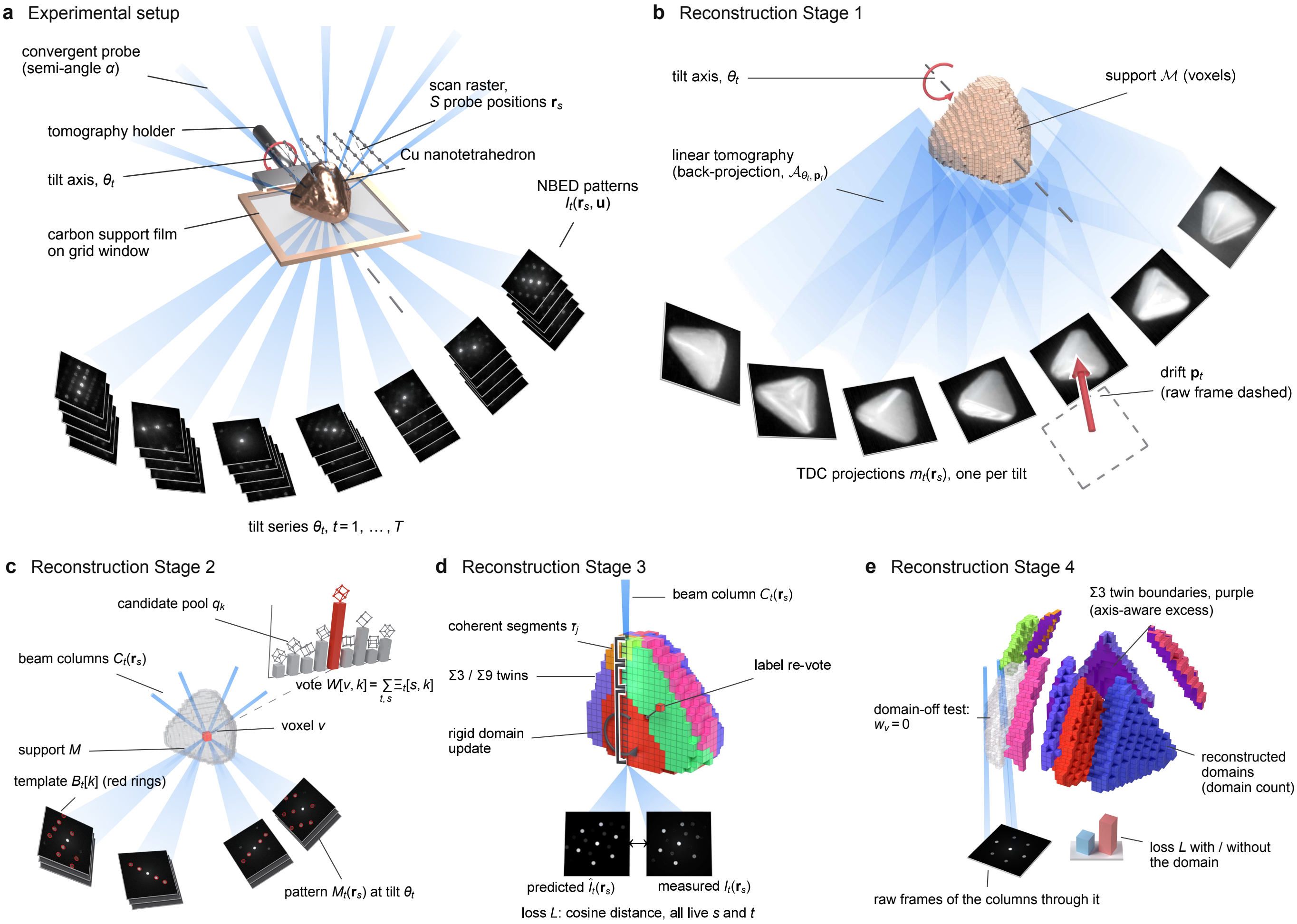

**Fig. 1 | Measurement and four-stage reconstruction in ACOM tomography. a**, A convergent probe of semi-angle $\alpha$ scans $S$ positions $\boldsymbol{r}_s$ across the specimen (dashed lines, flyback) at each tilt $\theta_t$ and records one nanobeam diffraction pattern $I_t(\boldsymbol{r}_s, \boldsymbol{u})$ over detector pixels $\boldsymbol{u}$ per position; shown are the Stage 1 volume of the Cu nanotetrahedron and its measured patterns at seven tilts from $-60°$ to $+60°$ ($3 \times 3$ probe positions averaged). The schematic rotates the beam; in the experiment the holder tilts. **b**, Stage 1 aligns the per-tilt scan drift $\boldsymbol{p}_t$ from transmitted-disk-complement projections $m_t(\boldsymbol{r}_s)$ (dashed outline, unaligned frame) and reconstructs the specimen support $\mathcal{M}$ by regularized linear tomography. **c**, Stage 2 scores the patterns along every beam column $\mathcal{C}_t(\boldsymbol{r}_s)$ through support voxel $v$ against templates $B_t[k]$ of candidate orientations $k$ (red rings, matched reflections) and accumulates the cross-tilt vote $W[v, k]$. **d**, Stage 3 combines Noisy-OR presence tomography (probabilistic Bragg-spot presence along rays) and isotropic graph cuts with label-constrained refinement (LCR), which groups aligned column voxels into coherent segments $j$ of length $\tau_j$ and minimizes the raw-frame pattern loss $\mathcal{L}$. **e**, Stage 4 tests every domain without ground truth by domain-off and domain-swap tests and twin-law crystallography (axis-aware $\Sigma 3$ for cubic specimens; $\Sigma$ is the reciprocal density of coincident lattice sites). Panels **b–e** render the reconstructed Cu nanotetrahedron on a coarse $32^3$ grid with cubic inverse pole figure (IPF-$x$) colors (specimen $x$ axis, perpendicular to the tilt axis $y$); vote and domain-off bar heights in **c** and **e** are illustrative.

## Dense multi-grain overlap and buried grains in simulation

We benchmark ACOM tomography on two dense simulated polycrystals with ground truth (Extended Data Table 1, Fig. 2): a 70-grain hcp α-Ti focused-ion-beam (FIB) lamella ($\pm 60°$ tilt, median 3–4 and up to 10 grains per ray) and a 75-grain fcc Ni–W needle ($-85°$ to $+90°$, 10 buried grains including two buried $\Sigma 3$ coincidence-site-lattice (CSL) twins, up to 10 crystals per ray), under kinematic (0.131° convergence cone) and 1.0°-precessed dynamical Bloch-wave diffraction (Methods; Supplementary Tables 3–4). On a shallow five-grain Cu control ($\leq 3$ grains per ray), our top-1 reimplementation of 2D-ACOM + SIRT[3,17] (Methods) recovers all grains and twins (Fig. 2 g, left): two-dimensional tracking works under sparse overlap.

Under dense overlap, two-dimensional tracking fails in per-tilt indexing rather than tomography (Supplementary Table 5). On kinematic α-Ti, 2D-ACOM + SIRT reaches 73.8% accuracy (94% of grains) but adds 213 stray domains and 29.4° median plane error, whereas oracle SIRT with exact orientations reaches 82.2% with no stray domains, attributing the loss to per-tilt indexing errors. ACOM tomography reaches 92.6% (0.165° median error) and recovers all 70 grains, both buried grains, and all six $\{10\bar{1}2\}$ twins.

Beam precession separates the methods further (Fig. 2 a–c, g–h). Denser overlap and dynamical swings drop 2D-ACOM + SIRT on α-Ti to 74% of grains and 57.0% accuracy (280 stray domains), while oracle SIRT rises to 89.2%. With silhouette-clipped foil surfaces (Supplementary Note 10), ACOM tomography reaches 95.2% accuracy (no stray domains; 92.9% on the two buried grains versus 73.6% for oracle SIRT, Fig. 2 g, right), recovers all grains and twins, places boundary planes within 3.10°, and identifies all seven $\{10\bar{1}2\}$ twin boundaries with no false positives (twin share 2.3%, as in the ground truth, versus 0.69% random, against 56 spurious twins for 2D-ACOM + SIRT; Supplementary Table 6).

On the Ni–W needle (Fig. 2 d–f), ACOM tomography recovers all 10 buried grains and all seven $\Sigma 3$ twins under kinematic diffraction using uniform Potts weights (85.9% accuracy, 3.68° plane error versus 77.8% and 10.6° for 2D-ACOM + SIRT), indicating that planar twins come from the diffraction data. Under precessed Bloch diffraction, oracle SIRT with exact orientations reaches a slightly higher all-crystal accuracy within 5° than ACOM tomography (84.7% versus 84.0%; Fig. 2 g, left). The oracle is not available in practice. The blind 2D-ACOM + SIRT reaches 69.0%, misses three buried grains and four twins, and creates 135 stray domains. ACOM tomography matches all 75 grains one-to-one with no stray domains and recovers all ten buried grains, with the highest buried-grain accuracy of the three methods (85.3%; Fig. 2 g, right; 84.0% overall accuracy, 4.53° plane error; Extended Data Table 1). Presets, Bloch-wave diagnostics, and single-particle Cu controls appear in Supplementary Notes 2–4 and Supplementary Fig. 2.

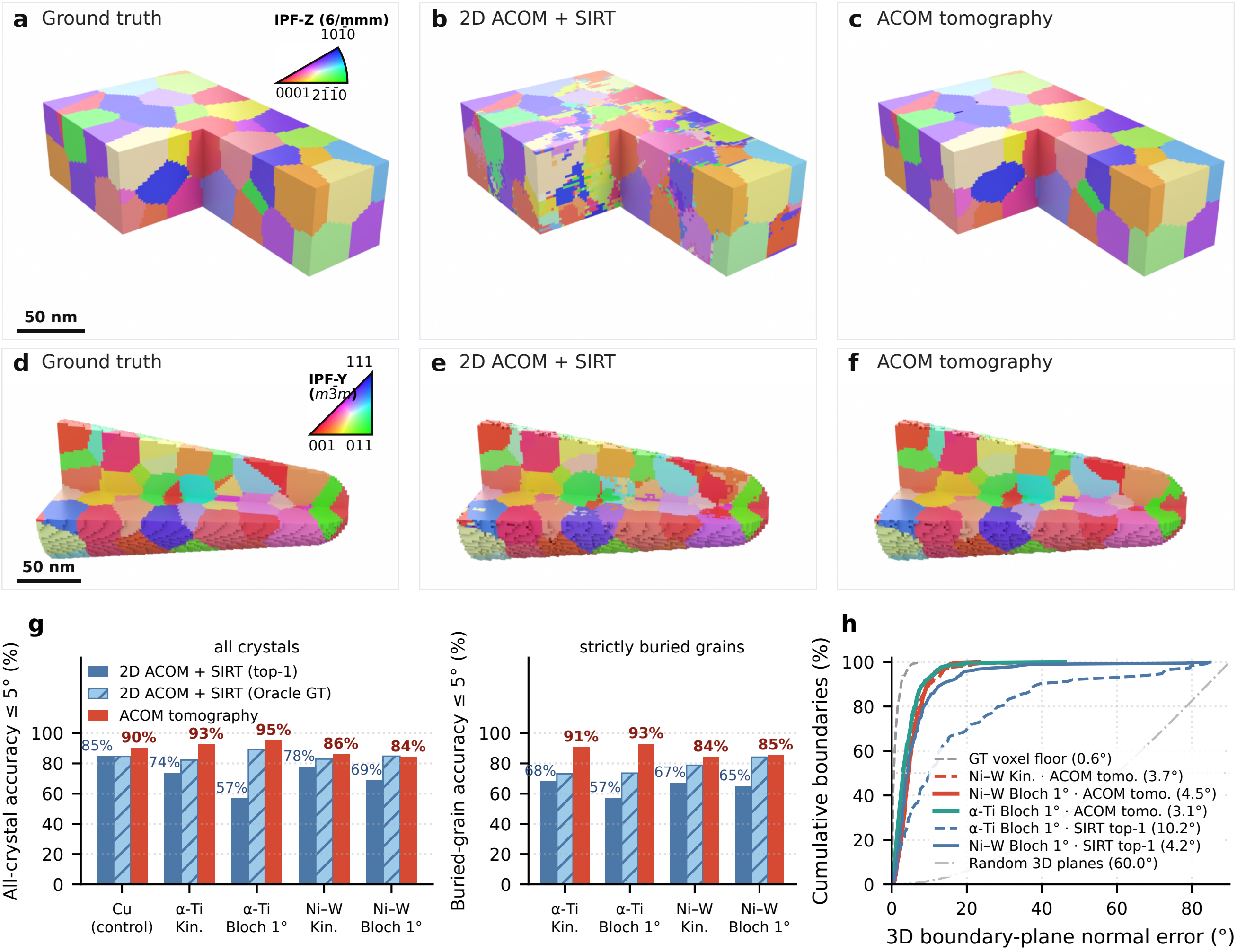

**Fig. 2 | Simulation study of dense multi-grain overlap, non-cubic crystal symmetry, and five-parameter boundary-plane accuracy under 1.0°-precessed dynamical diffraction.** **a**–**c**, Quarter-cutaway 3D renderings of the simulated 70-grain hcp α-Ti FIB lamella (Laue group $6/mmm$, $\pm 60°$ tilt, $232 \times 136 \times 64$ $nm^3$, 2.0 nm voxels, hexagonal IPF-Z color key in **a**): ground truth (**a**), top-1 2D-ACOM + SIRT (**b**, 57.0% overall, 52/70 grains, 280 stray domains, 10.2° plane error), and slab-clipped ACOM tomography with uniform Potts weights (equal graph-cut penalty for every boundary) and rigid Stage 3B polish (**c**, 95.2% overall / 95.2% in-support, 70/70 grains, 6/6 $\{10\bar{1}2\}$ twins, 3.10° plane error, no stray vacuum voxels on all six faces). **d**–**f**, Quarter-cutaway renderings of the simulated 75-grain fcc Ni–W tapered APT needle (Laue group $m\bar{3}m$, $-85°$ to $+90°$ tilt, 232 nm tall tapering from 112 nm base to 56 nm hemispherical apex, 4 median grains across thickness, cubic IPF-Y key along the needle axis in **d**): ground truth (**d**), top-1 2D-ACOM + SIRT (**e**, 69.0% overall, 60/75 grains, 135 stray domains, 7/10 buried grains, 4.21° plane error), and sweep-free interface-polished ACOM tomography (**f**, 84.0% overall / 85.7% in-support, exact 75/75 grain bijection with 0 split and 0 stray, 10/10 buried grains at 85.3%, 7/7 $\Sigma 3$ twins at 77.0%, 4.53° plane error). **g**, Orientation accuracy within 5° across all five synthetic suites (including the five-grain Cu shallow-overlap control): all crystals (left) and strictly buried grains only (right; the Cu control has none). **h**, Cumulative distributions of 3D boundary-plane normal error against exact analytical Voronoi and twin habit planes ($\geq 25$ voxel-face pairs per matched boundary) compared with the discrete $128^3$ voxelization floor (0.59° on Ni–W plotted; 0.39° on α-Ti) and random 3D planes (60.0° median).

## Twin architecture of a Cu nanotetrahedron

We evaluate experimental tilt series by Stage 4 reference-free checks (Methods; Brandon $\Sigma 3$ tolerance $15°/\sqrt{3} = 8.66°$, 2.4% random rate).[32,33] On the Cu nanotetrahedron (Fig. 3, Supplementary Movie 1), bright-field contrast inversions and Bragg flashing degrade the thick core, so Stage 1 uses outside-detector total flux with iterative projection matching (Supplementary Notes 5–6). At 1.08 nm voxels, LCR baselines leave missing-wedge streaks, speckled interiors, or failed domain tests (Fig. 3 a, d, e), whereas ACOM tomography reaches the lowest kinematic and Bloch-wave loss (Supplementary Table 7) with 10 void-free single-piece domains passing both tests and 41.4% $\Sigma 3$ boundaries.

The 10 domains match Jeong *et al.*‘s three-facet, three-fivefold-edge architecture[34] (Fig. 3 b–c, f; Fig. 4 a, d; Supplementary Table 17): a tetrahedral core (37.7% volume, $184.5 \times 10^3$ $nm^3$, 70.6 nm diameter), three first-generation $\Sigma 3$ facet layers (T1–T3) within 1.4–4.5° of $\{111\}$ (RMS 1.1–2.3 nm), an untwinned fourth facet, and six second-generation edge wedges (E; 16.0% volume, thicknesses 7.2–9.3 nm). Outer $\{111\}$ surfaces sit at similar distances from the core centroid (40.9, 39.1, and 39.2 nm), yet first-generation layers follow T1 > T2 > T3 (90.3, 78.7, and $57.7 \times 10^3$ $nm^3$, mean thicknesses 15.6, 15.1, and 12.0 nm). The Core|T3 boundary lies 2.7–3.0 nm further outward than Core|T1 and Core|T2 (25.6 versus

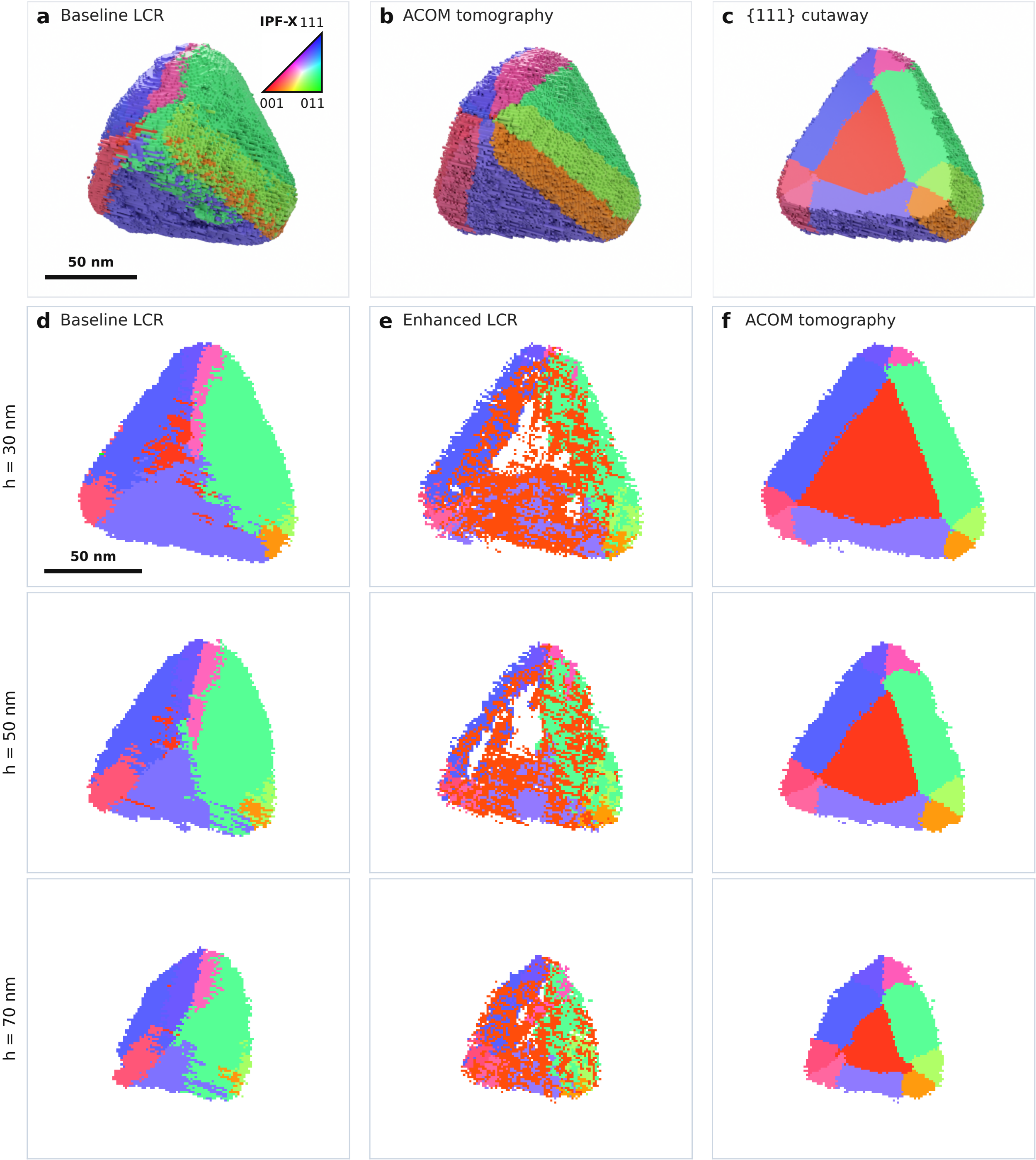

**Fig. 3 | Three-dimensional voxel orientation renderings and $\{111\}$ cross-sections of the experimental Cu nanotetrahedron.** All panels (**a–f**) share the unified cubic inverse pole figure color mapping along the specimen $x$ axis, perpendicular to the tilt axis $y$ (IPF-X, color key in **a**; 50 nm scale bars in **a** and **d**). **a–c**, 3D renderings: baseline LCR (**a**, 16 domains), ACOM tomography (**b**, 10 single-piece domains, 41.4% Brandon $\Sigma 3$, 87.3% above chance), and cutaway parallel to the untwinned $\{111\}$ bottom facet at height $h = 50$ nm above the base (**c**), exposing all 10 grains simultaneously: the solid red tetrahedral core bounded by straight $\{111\}$ $\Sigma 3$ twin layers on three facets (aligned within 1.4–4.5° of $\{111\}$) and three pairs of second-generation wedges completing three fivefold twin edges (Supplementary Movie 1). **d–f**, 2D slices parallel to the untwinned $\{111\}$ bottom facet at heights $h = 30$, 50, and 70 nm above the base (oriented to match **a–c**; $h = 50$ nm matches the cutaway in **c**): baseline LCR (**d**, missing-wedge streaking, 2/16 domain-off, 8/16 domain-swap), enhanced LCR on total-flux support with projection matching (**e**, 10 domains, leaving unregularized interior speckling and 25,679 eroded core voxels), and ACOM tomography (**f**, no interior voids, all 10 single-piece grains visible at every height).

22.9 and 22.6 nm; Fig. 4 d), leaving T3 thinner inside an externally symmetric tetrahedron, consistent with delayed face-3 twinning.

Around all three non-parallel $\langle 110 \rangle$ fivefold edges, sub-degree 3D orientation mapping resolves how this 100-nm fcc crystal accommodates the 7.36° closure deficit (Fig. 4 a–c; Supplementary Note 5, Supplementary Table 16). Every edge partitions the deficit identically by boundary generation (core to T, T to E, E to E): Core→T stays near ideal $\Sigma 3$ (70.34–70.77°, deficit −0.19° to +0.24°), T→E absorbs +0.87° to +1.76°, and the outer E→E seam absorbs +4.63° to +4.92° (75.16–75.45°, about 65% of the deficit; Fig. 4 b). Even the outer seams fall below Brandon’s (8.66°)[32] and Palumbo–Aust’s (6.00°)[35] $\Sigma 3$ cutoffs, so standard twin classification labels all 15 boundaries identically and hides this localization. This hierarchy holds in all six independent maps, and tilt-bootstrap, split-half, and initialization controls confirm it, as does a 19-subsector refit that resolves intra-domain bending (Fig. 4 c; Supplementary Note 5).

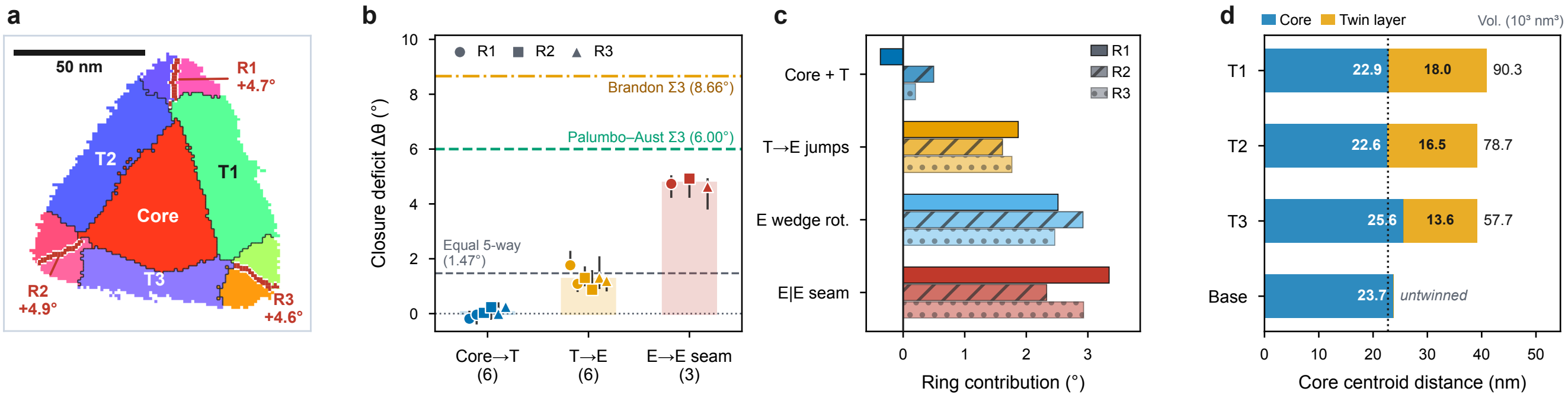

**Fig. 4 | Generation-ordered fivefold closure-deficit partition and three-dimensional twin-layer geometry of the Cu nanotetrahedron.** **a**, $\{111\}$ cross-section at height $h = 50$ nm above the untwinned base (unified cubic IPF-X colours as in Fig. 3 f; 50 nm bar) showing the core (Core), first-generation facet layers (T1–T3), six second-generation edge wedges, and the three planar outer E|E closing seams (crimson) along the three $\langle 110 \rangle$ fivefold edges (rings R1–R3; R1: $+4.7°$, R2: $+4.9°$, R3: $+4.6°$). **b**, Signed closure deficit $\Delta\theta = \theta_{\langle 110 \rangle} - 70.53°$, where $\theta_{\langle 110 \rangle}$ is the rotation about the shared edge axis and 70.53° the ideal $\Sigma 3$ angle, across all 15 ring boundaries grouped by generation (bars, category means; symbols, voxel values for R1–R3; vertical bars, 20-draw tilt-bootstrap 95% confidence intervals). All 15 boundaries fall inside both Brandon’s (8.66°)[32] and Palumbo–Aust’s (6.00°)[35] $\Sigma 3$ tolerances, yet the three outer seams lie 7.1–14.8 standard deviations above T→E and far above equal five-way sharing (1.47°). **c**, azimuthal decomposition of the 7.36° deficit per ring (after splitting T1–T3 radially and all six E wedges azimuthally), separating Core and T ($\approx 0°$), T→E interface jumps, intra-wedge E rotation about $\langle 110 \rangle$, and the discrete E|E closing-seam jump. **d**, Distances from the core centroid to each $\{111\}$ twin plane (blue, labelled in nm) and outer surface (amber, slab thickness in nm; untwinned base at bottom) alongside 3D first-generation layer volumes ($10^3$ $nm^3$, right), showing the outward 2.7–3.0 nm offset of Core|T3 relative to Core|T1 and Core|T2 (vertical dotted line).

Each outer E|E seam is a planar pure $\langle 110 \rangle$ tilt boundary (88.7–90.0° from $\langle 110 \rangle$, RMS 0.55–0.75 nm, area 1,334–1,373 $nm^2$), matching Frank–Bilby partial spacings of 1.8–3.0 nm. Whereas smaller Au decahedra (10–55 nm) relax elastically[36,37] and 5-nm icosahedra relieve misfit by hemispherical amorphization,[38] in this 100-nm Cu crystal most of the deficit sits in the outer wedge pair at all three edges, extending single-axis 2D Si/Ge observations[39] to three non-parallel axes, consistent with Jeong *et al.*‘s sequential twinning pathway.[34]

### Buried grains and twin lamellae in a 316L steel needle

To test buried-grain recovery inside a thick polycrystal, we recorded an unprecessed 200 kV, zero-loss-filtered 180° 4D-STEM tilt series of a high-pressure-torsion (HPT) austenitic 316L stainless-steel needle tip in the as-deformed (not annealed) saturation state (shear strain $\gamma > 100$; Methods; Fig. 5, Supplementary Movie 2; $4\times$-binned control in Supplementary Note 7 and Supplementary Fig. 4). Direct-beam saturation is absent, and sharp Bragg spots persist past 240 nm thickness.

At native 2.11 nm voxels, we solve the full 1.89 µm field of view as one seamless $256 \times 904 \times 256$-voxel volume and restrict main-text analysis to the 0–1.00 µm tip (10–240 nm diameter, 2.11 million voxels; Fig. 5 a–e, Supplementary Table 9). This region resolves 175 domains (13.1% domain-pair Σ3 boundaries, 5.4 times random). Beyond 240 nm thickness (up to 362 nm base; Supplementary Note 11, Supplementary Figs. 7–8, Supplementary Table 18), increasing grain overlap ($\approx d/(25\text{ nm})$ grains per ray) and multiple scattering lower split-half agreement to 62.4% (240–304 nm) and 52.5% (305–362 nm), defining quantitative ($\leq 160$ nm), grain-topology ($\leq 240$ nm), and qualitative ($> 240$ nm) regimes.

Testing every strictly buried interior domain ($\geq 128$ voxels, no outer-surface voxels) enclosed within this tip directly against all 61 tilts of linear raw patterns, all 12 candidates (33–57 of 61 tilts) pass an internal consistency criterion: the raw-pattern loss must rise when the domain is removed (domain-off, $\Delta_{\text{off}} > 0$) and when it takes its worst-case neighbour’s orientation (domain-swap, $\Delta_{\text{swap}} > 0$) (Methods, Fig. 5 b, d–e; Supplementary Table 9). The 12 buried grains span 15.5–43.1 nm equivalent diameter, comprising an 11-grain near-apex cluster ($z = 196$–$357$ nm; largest 43.1 nm) and a 16.4 nm core grain buried 73–95 nm below all surfaces at $z = 941$ nm ($d = 235$ nm), whose four unique predicted reflections coincide with measured Bragg disks (Fig. 5 b). Across the full 1.89 µm needle, 24 of 34 buried candidates pass, dropping to 8 of 18 in 305–362 nm (Supplementary Note 11).

The boundary network quantifies the twin population and twinning mode (Fig. 6). In room-temperature HPT-processed modified 316L steel (grade A220), Scheriau *et al.*[40] and Renk *et al.*[41] observed fine deformation twins in two-dimensional TEM images of the saturation microstructure without measuring a quantitative twin-boundary density. Across the 0–1.00 µm tip (287 grains, 1,481 boundaries, 1.18 $µm^2$), Σ3 boundaries comprise 13.6% of boundaries by number (14.0% and 13.7% in 10–162 and 163–240 nm) and 19.9% of boundary area, whereas Σ9 and Σ27 boundaries account for only 0.34% (0.11–0.69% across bands and split halves), below random (1.6%) and far below the 12–23% measured in 3D annealed 304 steel and copper[42,43] (Fig. 6 a). These Σ3 boundaries deviate from the exact twin relation by a median 5.7°, so their count varies continuously with tolerance (Fig. 6 b); this spread is expected when twins formed during HPT undergo further plastic strain and drift from exact coincidence. In 96 of 106 grains with at least two Σ3 neighbours (90.6%, versus 14.1% random; 81.4% and 97.1% in the two bands, 85.3–92.9% in split halves), all Σ3 neighbours share one $\{111\}$ plane (Fig. 6 c), forming parallel lamellae that meet along low-angle boundaries (243 of 243 intersections) rather than Σ9 (Fig. 6 d); none of the 10 grains in the Cu nanotetrahedron uses a single plane. Because this disk was never annealed or recrystallized (Methods), we attribute the parallel single-plane lamellae to deformation twinning, whereas recrystallized annealing twins generate Σ9–Σ27 chains,[42,43] a distinction that requires complete 3D neighbour connectivity. Individual Σ3 boundary planes are not resolved at 2.11 nm voxels: local-patch angles to $\{111\}$ match random planes under the 48-frame permutation null (2.0% within 10° versus 1.5% random; rank 9/48), and 32.4% of Σ3 patches reproduce between independent split halves, with an 18.6° median normal difference (Supplementary Note 8, Supplementary Fig. 5).

Finally, on the archival 17-tilt, 1°-precessed Ni–W needle dataset of Das *et al.*[3] (Supplementary Note 9, Supplementary Fig. 6, Supplementary Movie 3), we reproduce all five published apex grains within 2.3–3.0° and resolve a sixth Σ3 twin domain on the flank.

## Discussion

Unlike grain-projection 4D-SPED tomography[3,15–17,19] or tilt-consistency filtering of two-dimensional templates,[44] ACOM tomography solves for orientations directly on the 3D grid against raw diffraction patterns. Relative to X-ray 6D solvers,[21–26,29] combining cross-tilt voting, convex Noisy-OR presence tomography, isotropic graph cuts, and differentiable column refinement bypasses the single-voxel coherence barrier. This global formulation likely explains why 1° beam precession degrades 2D tracking yet improves ACOM tomography: exciting more Bragg reflections per grain crowds single-view diffraction patterns and confuses per-tilt indexing, whereas Stage 3A uses those additional reflections as geometric constraints across tilts while remaining insensitive to dynamical intensity variations.

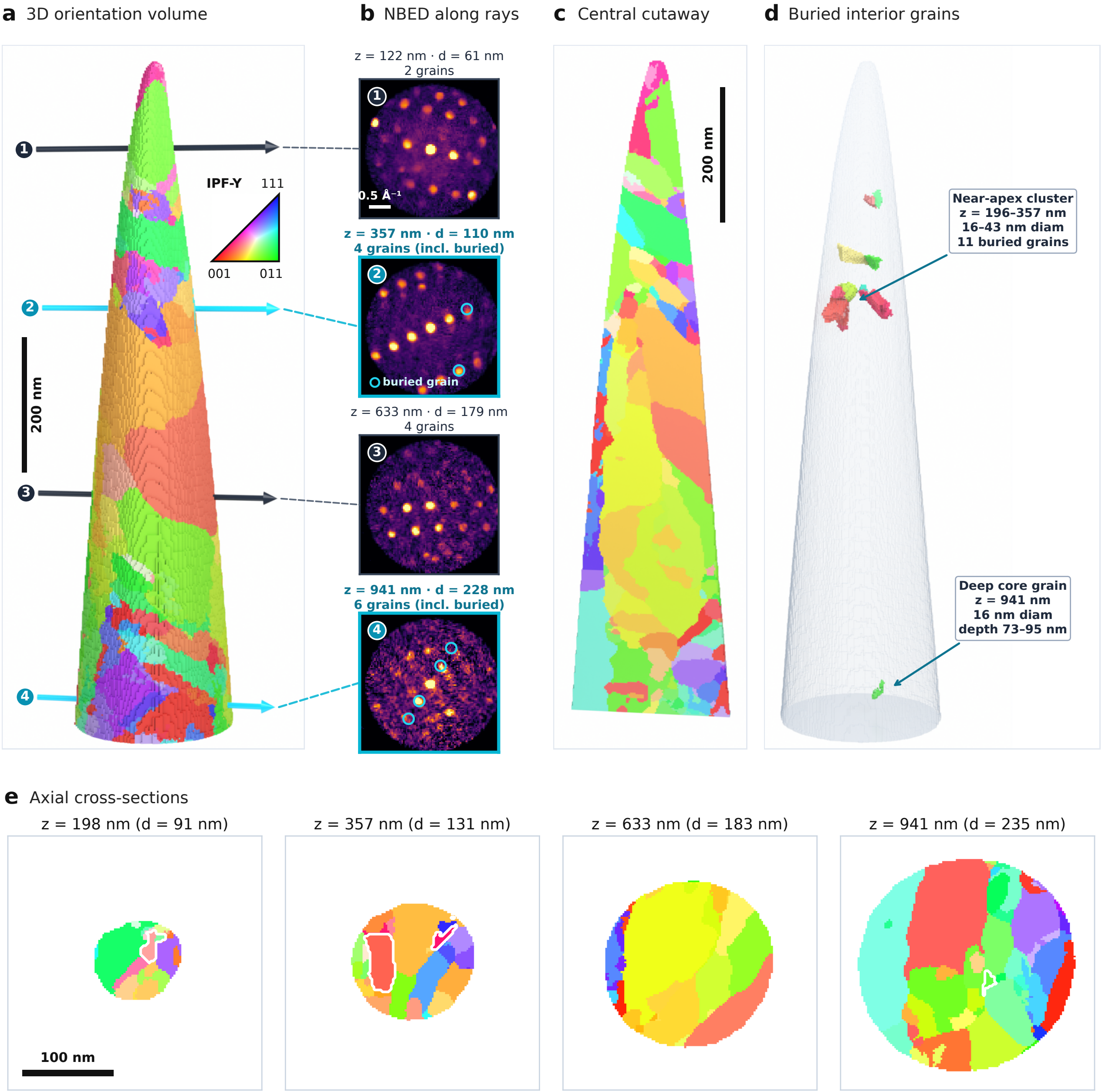

**Fig. 5 | ACOM tomography reconstruction, measured diffraction rays, and tested buried interior grains in a nanocrystalline 316L stainless-steel needle tip.** All orientation maps (**a**, **c–e**) share one unified cubic inverse pole figure color mapping along the needle/tilt axis (IPF-Y, key in **a**). **a**, 3D rendering of the 0–1.00 μm tip (10–240 nm diameter, 2.11 nm voxels, 2.11 million assigned voxels, 175 domains $\geq 64$ voxels, 200 nm scale bar; cut from the seamless 1.89-μm single-volume reconstruction in Supplementary Fig. 7) pierced by four electron-beam rays at tilt $+13.0°$ (rays and corresponding diffraction patterns in cyan and black). **b**, Corresponding measured raw 4D-STEM nanobeam diffraction patterns (log-scaled $3 \times 3$ scan-position means), spanning 61–228 nm thickness and 2–6 overlapping grains along the beam; cyan circles on rays 2 and 4 mark forward-predicted unique Bragg reflections of the traversed buried interior grains (at axial distances $z = 357$ nm and $941$ nm from the apex), coinciding directly with measured Bragg disks. **c**, Central longitudinal cutaway (200 nm bar) revealing sharp internal grain boundaries and buried grains. **d**, Translucent outer needle shell exposing all 12 strictly buried interior grains passing both domain-off and neighbour domain-swap test (Supplementary Table 9), comprising an 11-grain near-apex cluster (16–43 nm diameter) and a 16 nm core grain buried 73–95 nm below all surfaces at $z = 941$ nm. **e**, Four unbinned axial cross-sections from 91 nm to 235 nm diameter ($z = 198, 357, 633,$ and $941$ nm), with buried grains that pass both Stage 4 tests outlined in white.

Dynamical scattering limits both kinematic pattern fidelity and usable specimen thickness. On dynamical Cu simulations, kinematic scoring underestimates even the exact ground truth (Supplementary Note 3), and rescoring experimental Cu with Bloch waves improves pattern agreement (Supplementary Table 7); larger precession angles approaching 2° would move intensities closer to the kinematic limit.[45] In the 316L needle, stronger scattering and grain overlap set a practical 240-nm ceiling at 200 kV for reliable grain topology, beyond which split-half agreement and buried-grain verification decline steeply (Supplementary Note 11). Intergranular double diffraction is also treated only approximately: Stage 3A down-weights two-grain $\boldsymbol{g}_a + \boldsymbol{g}_b$ reflections only in few-grain volumes (because dense polycrystals saturate detector space), and Stage 3B sums column intensities incoherently without rediffraction.

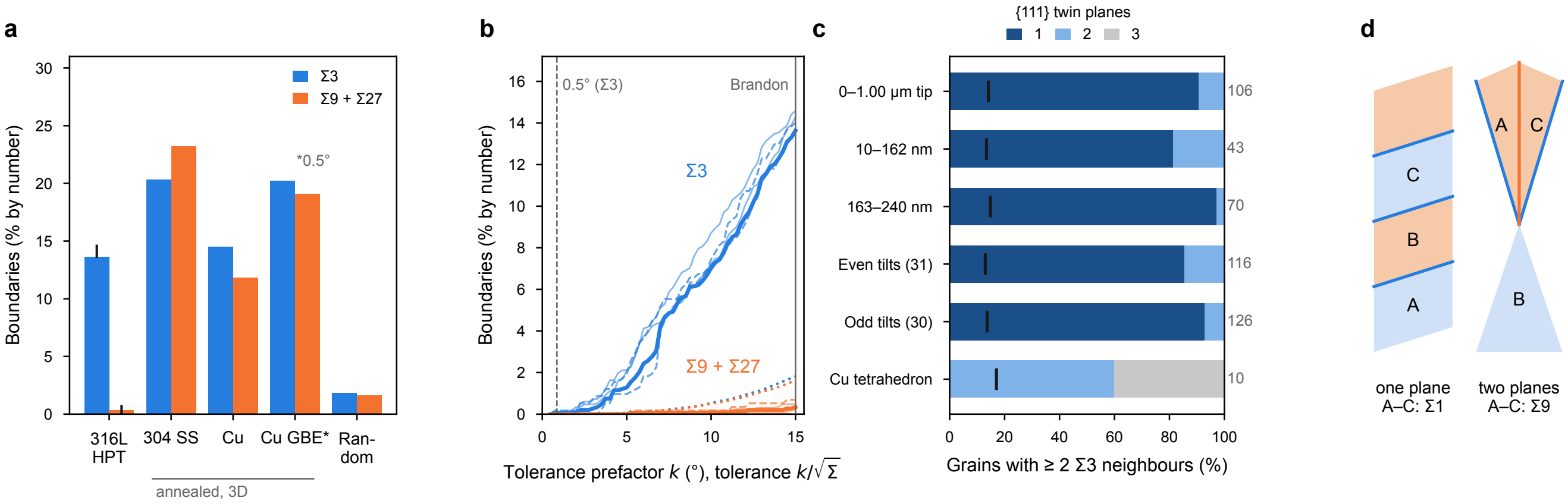

**Fig. 6 | Twins in the 316L needle form single-plane lamellae.** **a**, Number fraction of $\Sigma3$ and of $\Sigma9$ plus $\Sigma27$ boundaries in the 0–1.00 µm tip cut ($\leq 240$ nm diameter, 1,481 boundaries; vertical bars, range across the tip, its 10–162 and 163–240 nm bands, and independent 31-even and 30-odd split halves), in three-dimensional maps of annealed 304 stainless steel and conventionally processed copper[42] (Brandon criterion), in grain-boundary-engineered copper[43] (GBE; 0.5° tolerance), and for random misorientations. **b**, The same fractions for the 316L tip against the tolerance prefactor $k$ (tolerance $k/\sqrt{\Sigma}$; Brandon criterion, $k = 15°$); thick lines, 0–1.00 µm tip; dashed lines, 10–162 and 163–240 nm bands; thin lines, independent even and odd split halves; dotted lines, random misorientations. The $\Sigma3$ fraction rises without a plateau, because the $\Sigma3$ boundaries deviate from the exact twin by a median 5.7° and up to the 8.7° Brandon limit. **c**, Number of distinct $\{111\}$ twin planes used by the $\Sigma3$ neighbours of each grain with two or more $\Sigma3$ neighbours (count at right), for the 0–1.00 µm tip, its 10–162 and 163–240 nm bands, the independent even and odd split halves, and the Cu nanotetrahedron; black ticks, single-plane fraction expected for randomly chosen planes. The second-best plane is at least 31° worse than the chosen one for every boundary. **d**, Twins on one $\{111\}$ plane give parallel lamellae, in which two twins of grain B are related to each other by a low-angle boundary (left); twins on two planes give a $\Sigma9$ boundary between them (right).

The method has two limitations. First, Stages 1–2 need specimen-specific preprocessing (slab clipping, total-flux support, or no residual voting on 8-bit saturated frames), selectable *a priori* from raw frames (Supplementary Table 1). Second, each run assumes one known, unstrained phase, leaving multi-phase coexistence, sub-voxel mixing, and elastic lattice strain open for future extensions of the method (HPT steel is confirmed austenite-only, without modeled lattice strain; Methods). Because Stage 3A uses only Bragg-spot presence, it could initialize a future differentiable Bloch-wave tomography.[14,46,47]

By solving globally for crystal occupancy before refining against raw 4D-STEM tilt series, ACOM tomography recovers boundary planes to 3–5° in dense simulated polycrystals, and maps 175 domains and 12 buried grains at 2.11 nm voxels in a 316L stainless-steel needle tip up to 240 nm thick. On the materials side, volumetric orientation mapping shows that most of the 7.36° five-fold closure deficit in a 100-nm Cu nanotetrahedron sits in the outer second-generation wedge pair at all three $\langle 110 \rangle$ edges, and that deformation twins in as-deformed HPT 316L steel comprise 13.6% of boundaries (19.9% by area) as single-plane lamellae rather than multiple-twin chains. Within its single-phase, unstrained scope, ACOM tomography gives a direct volumetric route to buried grains, 3D orientations, and five-parameter boundary networks in dense nanomaterials.

## Methods

### Specimens and data acquisition

Synthetic benchmarks are detailed in Supplementary Note 10.

The experimental Cu nanotetrahedron[34] was recorded at 200 kV without precession on a DECTRIS ARINA detector (bin 1, 140 pA, 27 tilts from $-70°$ to $+60°$ in 5° steps, 200 µs dwell, $1.5 \times 10^3$ $e^-$ $Å^{-2}$ per tilt, $4.0 \times 10^4$ $e^-$ $Å^{-2}$ cumulative, 1.084 nm step, reciprocal sampling $\Delta k = 0.03330$ $Å^{-1}$ $px^{-1}$, probe semi-angle $\alpha = 1.72$ mrad) and reconstructed at $64^3$ (2.17 nm) and $128^3$ (1.084 nm) onto $96^2$ frames.

The steel specimen was austenitic 316L (grade A220, voestalpine Böhler Edelstahl; at.%: 18.8 Cr, 13.8 Ni, 1.7 Mn, 1.6 Mo, 0.6 Si, 0.3 N, 0.1 C, balance Fe[48]). Disks (30 mm diameter, 11 mm thick) underwent room-temperature HPT at 4.8 GPa for $N = 15$ turns at 0.1 rpm[49] (heating $< 50$ °C; final thickness $t_{\mathrm{disk}} \approx 7.5$ mm, 50 nm TEM grain size[41]) and were studied as-deformed, not annealed (the recovery annealing of Ref.[48] concerns separate disks). A needle was FIB-lifted near the rim ($r \approx 15$ mm, 100 µm below the surface; shear strain $\gamma = 2\pi N r / t_{\mathrm{disk}} > 100$, well inside saturation) onto a CuBe pin; because its orientation relative to the shear direction is not independently fixed, grain shapes and twin planes are not assigned to the shear direction. Unlike lower-Ni 316L heats that transform to ε- and $\alpha'$-martensite during HPT,[50] A220 deforms by mechanical twinning at room temperature, forming ε-martensite only at $-196$ °C.[40] Angel's relation[51] yields $M_{\mathrm{d30}} \approx -77$ °C (temperature at which 30% true strain transforms half the austenite to martensite), and a histogram of 2.09 million Bragg-peak radii across 183,000 patterns shows no bcc $\{200\}/\{211\}$ or hcp $\{10\bar{1}2\}$ peaks, confirming single-phase austenite. Unprecessed 200 kV NBED tilt series were acquired on a DECTRIS ARINA detector (68 µs dwell, 14.7 kHz, $96^2$ frames, no saturation; 220 pA from vacuum-frame counts, $2.1 \times 10^2$ $e^-$ $Å^{-2}$ per scan, $4.2 \times 10^4$ $e^-$ $Å^{-2}$ over all 201 recorded tilts) over $1,024 \times 300$ scan steps (2.110 nm step), stitching two arcs into 61 tilts at 3° steps over 180° (Supplementary Note 10; calibrated $\Delta k = 0.03385$ $Å^{-1}$ $px^{-1}$, $\alpha = 2.08$ mrad, lattice parameter $a = 3.590$ Å, Fe templates; Supplementary Tables 3–4).

The archival 17-tilt, 1°-precessed Ni–W needle dataset[3] and its preprocessing are described in Supplementary Note 10.

### Measurement geometry and crystal-orientation representation

ACOM tomography takes a 4D-STEM NBED tilt series recorded at $T$ specimen tilts $\theta_t$ ($t = 1, \ldots, T$) about a fixed goniometer axis. At each tilt, a convergent probe (semi-angle $\alpha$) scans $S$ positions $\boldsymbol{r}_s$ ($s = 1, \ldots, S$), measuring patterns $I_t(\boldsymbol{r}_s, \boldsymbol{u})$ at detector pixels $\boldsymbol{u}$ with reciprocal sampling $\Delta k$ in the non-overlapping nanobeam ACOM regime.[4]

The specimen is discretized on an isotropic Cartesian voxel grid of rectangular extent $(N_z, N_y, N_x)$ (voxel edge equal to the scan step, restricted to the active support $\mathscr{M}$ defined in Stage 1). Each voxel $v$ carries a unit-quaternion orientation $q_v$ and scalar crystallinity weight $w_v$. At tilt $t$, crystal-frame reciprocal-lattice vectors $\boldsymbol{g}^{\mathrm{cryst}}$ map to the laboratory frame as

$$\boldsymbol{g}^{\mathrm{lab}} = R_t\, R(q_v)\, \boldsymbol{g}^{\mathrm{cryst}}, \tag{1}$$

where $R(q_v) \in \mathrm{SO}(3)$ is the crystal-to-specimen rotation and $R_t$ the known tilt rotation. The beam column $\mathscr{C}_t(\boldsymbol{r}_s)$ is the ordered sequence of voxels traversed by ray $(t, s)$ mapped back into specimen coordinates by $R_t^\top$.

## Differentiable column-level forward model

Each beam column $\mathscr{C}_t(\boldsymbol{r}_s)$ splits into $J_t(\boldsymbol{r}_s)$ coherent segments, each a contiguous run of aligned voxels; segment $j$ has orientation $q_j$, coherent length $\tau_j$, and the crystallinity weight $w$ of its voxels. For incident beam direction $\hat{\boldsymbol{z}}$, relativistic electron wavelength $\lambda$, and effective surface normal $\hat{\boldsymbol{n}} = \hat{\boldsymbol{z}}$, the excitation error $s_{\boldsymbol{g}}$ of reflection $\boldsymbol{g} = \boldsymbol{g}^{\mathrm{lab}}$ on the Ewald sphere is[52]

$$s_{\boldsymbol{g}} = \frac{2\,\boldsymbol{g} \cdot \hat{\boldsymbol{z}} - \lambda\,|\boldsymbol{g}|^2}{2\,\hat{\boldsymbol{n}} \cdot \hat{\boldsymbol{z}} - 2\lambda\,\boldsymbol{g} \cdot \hat{\boldsymbol{n}}}, \tag{2}$$

striking the detector at $\boldsymbol{u}_{\boldsymbol{g}} = \boldsymbol{u}_0 + (g_y^{\mathrm{lab}}, g_x^{\mathrm{lab}})/\Delta k$ relative to direct-beam center $\boldsymbol{u}_0$. Representing convergence, finite coherent thickness $\tau$, lattice bending, and dynamical broadening as a truncated Gaussian envelope gives the intensity of reflection $\boldsymbol{g}$ from a segment with rotation $R$ (so that $\boldsymbol{g}^{\mathrm{lab}} = R\,\boldsymbol{g}^{\mathrm{cryst}}$) and coherent length $\tau$:[9]

$$\begin{aligned} I_{\boldsymbol{g}}(R, \tau) = {} & w^2 \left(|U_{\boldsymbol{g}}|^2\right)^{\omega} f_{\mathrm{thick}}(\tau, \boldsymbol{g}) \exp\!\left(-\frac{s_{\boldsymbol{g}}^2}{2\sigma_{\mathrm{eff}}^2}\right) \\ & \times \mathbb{1}\left[|s_{\boldsymbol{g}}| \le n_\sigma \sigma_{\mathrm{eff}}\right], \end{aligned} \tag{3}$$

where $U_{\boldsymbol{g}} = F_{\boldsymbol{g}}/(\pi V_{\mathrm{cell}})$ ($\text{Å}^{-2}$) is the relativistic crystal-potential Fourier coefficient[53] (structure factor $F_{\boldsymbol{g}}$, unit-cell volume $V_{\mathrm{cell}}$), $\mathbb{1}[\cdot]$ is the indicator function, $n_\sigma = 3$ is the truncation cutoff in units of $\sigma_{\mathrm{eff}}$, and $\omega$ compresses intensity dynamic range ($\omega = 0.5$ in Stage 2, $\omega = 1$ in Stage 3). In the kinematic limit, $\sigma_{\mathrm{eff}} = \sigma_0$, the base excitation-error width calibrated from raw frames, and $f_{\mathrm{thick}} = \tau^2$. Beyond this limit, two differentiable quasi-dynamical terms capture: (i) convergence and inverse-thickness relrod broadening, $\sigma_{\mathrm{eff}}(\tau, \boldsymbol{g}) = \left[\sigma_0^2 + (\alpha\,|\boldsymbol{g}_\perp|)^2 + (c_\tau/\tau)^2\right]^{1/2}$, with $\boldsymbol{g}_\perp$ the component of $\boldsymbol{g}$ normal to $\hat{\boldsymbol{z}}$ and $c_\tau = 0.443/\sqrt{2 \ln 2} \approx 0.376$, which gives the added Gaussian term the same half-width at half-maximum, $0.443/\tau$, as the slab shape function $\sin^2(\pi\tau s_{\boldsymbol{g}})/(\pi s_{\boldsymbol{g}})^2$; and (ii) monotone thickness saturation, $f_{\mathrm{thick}}(\tau, \boldsymbol{g}) = \left[(\xi_{\boldsymbol{g}}/c_k) \tanh(c_k \tau/\xi_{\boldsymbol{g}})\right]^{2\omega} \tau^{2(1-\omega)}$, with extinction distance $\xi_{\boldsymbol{g}} = (\lambda\,|U_{\boldsymbol{g}}|)^{-1}$ and knee at $\xi_{\boldsymbol{g}}/c_k$. With the two-beam knee ($c_k = \pi$), the envelope saturates at the maximum of the two-beam Pendellösung oscillation; with the extinction-length knee ($c_k = 1$), the knee lies at $\xi_{\boldsymbol{g}}$ and the plateau is $\pi^2$ times higher. Both forms keep the thin-crystal limit $f_{\mathrm{thick}} \to \tau^2$ for every $\omega$. The simulated benchmarks and the archival Ni–W series use $c_k = 1$; the experimental Cu and 316L steel data use $c_k = \pi$, apart from two Cu twin-cost ablations (Supplementary Table 2). Precession is modeled by averaging over an azimuthal ring of incident tilts. The reconstruction uses 8 azimuths for the $0.131°$ kinematic cone, 16 for the simulated $1°$ precession data (α-Ti and Ni–W) and 32 for the archival 17-tilt Ni–W series, whereas the unprecessed experimental data need none. Summing nearby reflections at their intensity-weighted centroid gives the forward pattern model

$$\begin{aligned} \hat{I}_t(\boldsymbol{r}_s, \boldsymbol{u}) = {} & I_t^{\mathrm{bg}}(\boldsymbol{r}_s, \boldsymbol{u}) + \sum_{j=1}^{J_t(\boldsymbol{r}_s)} \sum_{\boldsymbol{g}} I_{\boldsymbol{g}}(R_t R(q_j), \tau_j) \\ & \times K_{\mathrm{disk}}(\boldsymbol{u} - \boldsymbol{u}_{\boldsymbol{g}}), \end{aligned} \tag{4}$$

where $I_t^{\mathrm{bg}}$ is the direct beam and diffuse background, and $K_{\mathrm{disk}}$ is the measured bright-field disk kernel.

Coherent segments diffract as $I_{\boldsymbol{g}} \propto \tau^2$ for $\tau \ll \xi_{\boldsymbol{g}}$ before saturating under dynamical scattering;[52,54] beam precession only partially linearizes these intensities.[5,6] In voxel-wise optimization, flipping an isolated voxel of thickness $\Delta z \ll \xi_{\boldsymbol{g}}$ inside a host grain produces negligible $\Delta z^2$ signal while halving the host's coherent length, creating a single-voxel coherence barrier. Stage 3 therefore decouples global localization (Stage 3A) from continuous refinement (Stage 3B).

## Self-calibration from raw frames

Before reconstruction, six parameters are calibrated from the raw frames: (i) $\Delta k$ from Friedel rings; (ii) $\alpha$ and disk radius from the central disk and matched filter; (iii) tilt-axis azimuth from second-moment tilt invariance; (iv) detector flips/swaps over all eight square symmetries via voting consistency (Stage 2); (v) camera-length scale via cross-tilt sweep ($1.00 \pm 0.02$ on the phantom); and (vi) $\sigma_0$ from a 1D rigid refit (Stage 3B). On the Cu nanotetrahedron, this detected and corrected a transposed detector axis and 14% camera-length offset and gave $\sigma_0 = 0.0037\ \text{Å}^{-1}$ (Supplementary Table 4).

## Stage 1: scan-drift alignment and support tomography

Stage 1 maps each pattern to a mass-thickness proxy—linearized bright-field attenuation (LBF), transmitted-disk complement (TDC), or outside-detector total flux (TF) for thick strongly diffracting crystals—aligns per-tilt scan drift by common-line and center-of-mass initialization[55] plus optional iterative projection matching (PM), and reconstructs density via total-variation (TV)-regularized linear tomography while refining the three rotation angles of each tilt. Intersecting thresholded density with a multi-tilt visual hull defines $\mathscr{M}$; for limited-tilt lamellae, a fitted slab envelope removes the missing-wedge vacuum halo (Supplementary Note 10).

## Stage 2: cross-tilt orientation voting

Stage 2 scores a candidate pool $\{q_k\}_{k=1}^{K}$ ($K = 3{,}000$ cubic, $6{,}000$ hexagonal by default; doubled in the dense preset; $4{,}000$ on 316L), generated by filtering a deterministic Super-Fibonacci spiral[56] on the unit-quaternion sphere $S^3$ to the fundamental zone of the proper Laue group $\mathscr{G}$; $\mathscr{G}$ also governs all subsequent misorientations, means, and clustering. Evaluating Eq. 3 at a broad voting width $\sigma_{\mathrm{vote}} = 0.03\ \text{Å}^{-1}$ in place of $\sigma_0$, convolved with a disk-matched Gaussian, yields templates $B_t[k]$. The measured patterns $M_t(\boldsymbol{r}_s)$ are the frames after radial-median background subtraction and beam-mask removal. Each pattern is scored against each template by the cosine similarity sim:

$$\mathrm{sim}(\boldsymbol{y}, \boldsymbol{y}') = \frac{\langle \boldsymbol{y}, \boldsymbol{y}' \rangle}{\|\boldsymbol{y}\|\,\|\boldsymbol{y}'\|}, \quad \Xi_t[s, k] = \mathrm{sim}(M_t(\boldsymbol{r}_s), B_t[k]). \tag{5}$$

Back-projecting scores along rays through $v \in \mathscr{M}$ accumulates the cross-tilt orientation vote:[12,23,24]

$$W[v, k] = \sum_{t=1}^{T} \sum_{s} \mathbb{1}\left[v \in \mathscr{C}_t(\boldsymbol{r}_s)\right] \chi_t(\boldsymbol{r}_s)\, \widetilde{\Xi}_t[s, k], \tag{6}$$

where the indicator selects the scan positions $s$ whose beam column passes through voxel $v$, so that $W[v, k]$ adds the scores of all rays through $v$. The silhouette mask $\chi_t(\boldsymbol{r}_s) \in \{0, 1\}$ removes rays that miss the specimen, and $\widetilde{\Xi}_t$ is the raw or chance-centered score $\widetilde{\Xi}_t = \Xi_t - (1/K) \sum_{k'} \Xi_t[s, k']$. Following $\arg\max_k W[v, k]$, three reference-free steps (i) reassign low-margin voxels (Otsu threshold) to their highest-voting confident neighbor candidate, (ii) merge candidates within $1.5\times$ nearest-neighbor spacing by complete linkage, and (iii) absorb tiny fragments into their highest-voting adjacent domain. The orientations that remain after these steps are the candidates of Stage 3A.

## Stage 3A: presence tomography and isotropic graph cuts

Stage 3A starts from the $G$ remaining Stage 2 candidate orientations $q_c$ ($c = 1, \ldots, G$), first refined by 8 epochs of rigid orientation updates (Stage 3B). For cubic phases, the four Σ3 twin variants of up to four major domains (each covering at least 32 voxels and 2% of the support) can be added to the candidates before angular deduplication, as on the unbinned 316L volume. Each support voxel $v$ carries a probability vector $\boldsymbol{\rho}_v = (\rho_{v,1}, \ldots, \rho_{v,G})$ on the unit simplex $\mathcal{S}$ (nonnegative components with sum 1). The component $\rho_{v,c}$ is the probability that voxel $v$ belongs to candidate $c$. An optional OFF channel adds the component $\rho_{v,0}$, the probability that $v$ does not diffract (vacuum or amorphous material). The array $\boldsymbol{\rho}$ stacks all $\boldsymbol{\rho}_v$.

Stage 3A predicts only whether Bragg spots are present. It builds the exact sparse Siddon ray-chord matrix $A_t(\boldsymbol{r}_s, v)$ (Å).[57] At each tilt, predicted Bragg spots are pooled via weight-ordered radius-bounded clustering within one disk-overlap tolerance, preventing Debye–Scherrer ring percolation for $G \geq 50$. The visibility $\kappa_{t,m,c}$ of candidate $c$ in pooled spot $m$ is summed from its overlapping reflections, normalized to $\max|U_{\boldsymbol{g}}|$, and scaled by a grid-invariant inverse detection length $\kappa_{\text{scale}} = 0.1\ \text{Å}^{-1}$ (1 nm). For $3 \leq G \leq 16$, intergranular double-diffraction sums $\boldsymbol{g}_a + \boldsymbol{g}_b$ of reflections from two distinct candidates $a \neq b$ are down-weighted by $0.25\times$. Supplementary Table 2 lists, for each run, the spot clustering, $\kappa_{\text{scale}}$ and the form of this down-weighting. The dimensionless optical depth of pooled spot $m$ along ray $(t, s)$ is then linear in $\boldsymbol{\rho}$:

$$a_{t,s,m}(\boldsymbol{\rho}) = \sum_{v \in \mathcal{M}} A_t(\boldsymbol{r}_s, v) \sum_{c=1}^{G} \kappa_{t,m,c}\, \rho_{v,c}. \tag{7}$$

A zero-mean disk-minus-annulus matched filter maps every measured frame to soft spot probabilities $d_{t,s,m} \in [0, 1]$ via a logistic signal-to-noise-ratio (SNR) curve (threshold 3.0, slope 1.0). Under a Noisy-OR model, spot $m$ on ray $(t, s)$ is detected with probability $1 - (1 - \varepsilon_{\text{bg}})e^{-a_{t,s,m}}$, where $\varepsilon_{\text{bg}} = 0.02$ is the background false-alarm rate. The Stage 3A estimate $\widehat{\boldsymbol{\rho}}$ minimizes the negative log-likelihood of the soft detections under this model plus smoothed 3D isotropic vectorial TV, a convex problem over $\mathcal{S}$:

$$\begin{aligned}
\widehat{\boldsymbol{\rho}} = \underset{\boldsymbol{\rho}:\, \boldsymbol{\rho}_v \in \mathcal{S}\ \forall\, v \in \mathcal{M}}{\arg\min}\ & \frac{1}{N_{\text{obs}}} \sum_{t,s,m} \big[ (1 - d_{t,s,m}) a_{t,s,m} \\
& - d_{t,s,m} \log\big(1 - (1 - \varepsilon_{\text{bg}}) e^{-a_{t,s,m}}\big) \big] \\
& + \lambda_{\text{TV}}\, \text{TV}_{\text{3D}}(\boldsymbol{\rho}),
\end{aligned} \tag{8}$$

where $N_{\text{obs}}$ counts the $(t, s, m)$ observations and $\lambda_{\text{TV}}$ (Supplementary Table 1) weights the TV term, solved globally for up to 120 iterations of the fast iterative shrinkage-thresholding algorithm (FISTA)[58] with adaptive restart,[59] quadratic-majorization backtracking, exact simplex projection, and stopping tolerance $10^{-4}$ after iteration 5. Because shared and unique twin spots enter linearly, Eq. 8 separates overlapping twins without a quadratic coherence barrier.

Each support voxel $v \in \mathcal{M}$ then receives a discrete label $x_v \in \{1, \ldots, G\}$ ($\{0, \ldots, G\}$ with the OFF channel), the index of its candidate orientation. The label field $\boldsymbol{x} = (x_v)_{v \in \mathcal{M}}$ minimizes the energy

$$\begin{aligned}
E_{\text{GC}}(\boldsymbol{x}) = & \sum_{v \in \mathcal{M}} \left( -\log \widehat{\rho}_{v,x_v} \right) \\
& + \lambda_{\text{GC}} \sum_{(v,v') \in \mathcal{N}} \beta_{vv'}\, \psi(x_v, x_{v'}).
\end{aligned} \tag{9}$$

The first term favors, in each voxel, the candidates with high probability in $\widehat{\boldsymbol{\rho}}$. The second term adds a cost for each pair of neighboring voxels $v$ and $v'$ with different labels: $\mathcal{N}$ is the set of 26-connected voxel pairs (face, edge and corner neighbors), $\lambda_{\text{GC}}$ is the smoothness weight (Supplementary Table 1), and $\psi$ is the Potts penalty (0 for equal labels, 1 for distinct labels, optionally 0.5 on cubic Σ3/Σ9 pairs; Supplementary Note 10). The weights $\beta_{vv'}$ make the total cut cost approximate the true area of a grain boundary for all boundary orientations. By the Cauchy–Crofton formula, a surface area is proportional to the number of straight lines that cross it; each of the 13 neighbor directions represents the lines in its spherical-Voronoi cell of directions.[60] Face, edge and corner neighbors receive $\beta_{\text{face}} = 0.1831$, $\beta_{\text{edge}} = 0.1046$ and $\beta_{\text{corner}} = 0.0813$, which suppresses Manhattan staircasing on inclined $\{111\}$ planes. $\alpha$-expansion graph cuts[61] minimize Eq. 9; each binary expansion move is solved exactly by a minimum cut. After the graph cut, connected pieces smaller than 0.1% of the support (islands) are reassigned to an adjacent domain, and islands that touch no other domain are removed; this cleanup applies to all ACOM tomography runs except the archival 17-tilt Ni–W runs and the ground-truth fixed-point tests (Supplementary Table 2).

## Stage 3B: column-level label-constrained refinement

Stage 3B refines the rotations and boundaries of the Stage 3A domains against the raw patterns; each domain carries one rotation, and each voxel a positive crystallinity weight (Supplementary Note 10). Label-constrained refinement (LCR) alternates rigid domain-rotation updates by automatic differentiation through Eq. 4, neighbor boundary re-votes, and one-voxel interface-slab moves—each accepted only when lowering Eq. 10 without nucleating new domains. Boundary re-votes score each candidate change with the kinematic intensity, linear in the coherent length; depending on the rule set of the run, the baseline pattern to which these changes are added is either the same linear surrogate of Eq. 4, without relrod broadening and Pendellösung saturation, or the full Eq. 4 (Supplementary Table 2). In Eq. 4, aligned column voxels merge into coherent runs of length $\tau_j$ (Supplementary Note 10), and the measured disk kernel $K_{\text{disk}}$ prevents the artificial orientation splaying that a narrower kernel causes. The objective is the mean cosine distance $1 - \text{sim}$ (Eq. 5) between predicted $\hat{I}_t(\boldsymbol{r}_s)$ and measured $I_t(\boldsymbol{r}_s)$ across the $N_{\text{live}}$ live patterns (scan positions whose rays cross $\mathcal{M}$):

$$\mathcal{L} = \frac{1}{N_{\text{live}}} \sum_{t} \sum_{s \in \text{live}} \left[ 1 - \text{sim}\big(\varphi(\hat{I}_t(\boldsymbol{r}_s)), \varphi(I_t(\boldsymbol{r}_s))\big) \right], \tag{10}$$

with $\varphi(I) = \sqrt{\max(I, 0)}$ during refinement to balance dynamical low-index and angularly sensitive high-index disks.[9] All reported losses and above-chance fractions (Extended Data Table 1; Supplementary Tables 7–13) use linear intensities $\varphi(I) = I$.

The *rigid* preset fixes Stage 3A boundaries; *polish* and *full* add interface-slab passes and one re-vote sweep (acceptance rules, cleanup, and presets in Supplementary Note 10 and Supplementary Table 1).

## Stage 4: reference-free validation

Six reference-free diagnostics evaluate every reconstruction: (i) domain count and 26-connected pieces (4.85° merge; 8-voxel / 64-voxel physical-volume floor at $64^3$ / $128^3$); (ii) linear-intensity raw-frame loss (Eq. 10, $\varphi(I) = I$) and >best64 (live patterns beating the best of 64 random orientations[62]); (iii) domain-off and domain-swap ablations (zeroing each domain’s weight, analogous to atom removal,[63] or substituting each adjacent domain’s orientation, flagging any drop in Eq. 10; the domain-swap test also counts the tilts on which a domain predicts at least one observable reflection lying more than $2\Delta k$ from every reflection predicted for the other domains); (iv) axis-aware Brandon Σ3 share (angle within 8.66° of 60° and axis within 8.66° of $\langle 111 \rangle$ via $15°/\sqrt{\Sigma}$[32] applied separately, vs. 2.4% random in $2 \times 10^5$ cubic pairs[33]; for hcp α-Ti, $\{10\bar{1}2\}$ extension twins at $2\arctan\big(c/(\sqrt{3}a)\big) = 85.01°$ (lattice parameters $a$, $c$) about $\langle 11\bar{2}0 \rangle$ within 5°, vs. 0.69% in $4 \times 10^5$ random pairs); (v) interleaved even/odd split-half cross-validation (5° agreement, median misorientation, matched 3D Dice, and symmetric bound-ary distance); and (vi) cached incoherent per-segment Bloch-wave post-scoring (Bloch eigenvalues per tilt and domain, computed with absorptive thermal diffuse scattering (TDS) optical potentials, summed incoherently along columns).

### Reconstruction of the 316L steel needle

The unbinned volume (2.11 nm voxels, 0–1.89 µm, $256 \times 904 \times 256$ voxels, 9.26 million support voxels) was solved as one seamless rectangular grid: Stage 2 pooled candidates across 14 adaptive support-capped axial chunks ($\leq 10^6$ voxels, $K = 4,000$, plus the Σ3 twin variants of up to four major domains per chunk; 3.5° deduplication to 587 candidates), followed by one global Stage 3A Noisy-OR FISTA solve ($\lambda_{\mathrm{TV}} = 0.08$, 100 iterations) and one global Stage 3B rigid refinement (5 epochs, 4.5° coincidence-site-lattice (CSL) merge to 319 domains; Supplementary Note 10, Supplementary Table 1). Because thickness-dependent multiple scattering and grain overlap fragment labels beyond 240 nm, main-text analysis cuts this volume 1.00 µm from the apex (10–240 nm diameter, 2.11 million voxels, 175 domains; full 1.89 µm volume and per-band degradation in Supplementary Note 11, Supplementary Table 18). Every strictly buried interior domain ($\geq 128$ voxels, no 6-connected outer-surface voxels, not touching either axial end cap) was tested directly against all 61 tilts by raw-pattern domain-off and worst-case neighbour domain-swap and counted as verified only if the loss rose in both tests ($\Delta_{\mathrm{off}} > 0$, $\Delta_{\mathrm{swap}} > 0$; 12/12 lying entirely within the 1.00 µm tip, excluding one passing grain that crosses the cut; 24/34 across 1.89 µm; Supplementary Table 9); the domain-level Σ3 share counts boundaries with $\geq 32$ faces between domains $\geq 64$ voxels.

### 2D-ACOM + SIRT baseline and boundary-plane errors

For the 2D-ACOM + SIRT baseline, each pattern was indexed per tilt against a deterministic bank ($K = 10,000$ cubic, $20,000$ hexagonal; top-1, two-pass residual, or oracle), 8-neighbor coherence-filtered (10°), and clustered across tilts ($\geq 4$ tilts, $\geq 60$ pixels). Tracked grains were reconstructed from orientation-specific virtual dark-field projections (apertures $1.25 \times$ disk radius on reflections $> 1\%$ peak, normalized to constant tilt sum) via 5 non-negative SIRT iterations on the identical Stage 1 projector and support,[3,17,18] selecting one setting from 27 tested (Supplementary Note 10, Supplementary Table 14). Five-parameter boundary-plane errors used optimal Hungarian orientation-and-overlap matching[64] within 5°, singular-value-decomposition (SVD) plane fits on 6-connected face midpoints ($\geq 25$ faces, second singular value $\geq 1.5$ voxels), and acute angles against analytical Voronoi or twin habit planes ($128^3$ voxelization floors: 0.39° on α-Ti, 0.59° on Ni–W).

### Implementation and grid-resolution scaling

All stages are unit-tested GPU modules with custom kernels for ray projection, column tracing, coherent run-length recurrences, separable Gaussian splatting, and kinematic evaluation (Code availability). Complete single-GPU runtimes and memory footprints across $64^3$ to $256 \times 904 \times 256$ grids are listed in Supplementary Tables 12 and 15.

### Grain-boundary network and twin variants

Grains are 26-connected domain pieces ($< 64$ voxels merged into their largest neighbor). Boundaries are classified as low-angle ($< 15°$) or CSL up to Σ29 by Brandon’s criterion[32] on full misorientation, lowest Σ first (areas and planes in Supplementary Note 8). Each Σ3 neighbor of grain B is assigned to the $\{111\}$ plane of B minimizing residual misorientation after 180° rotation; random single-plane probability for $n$ Σ3 neighbors is $(1/4)^{n-1}$.

For the Cu nanotetrahedron fivefold rings, domains are matched to the 10-domain core–facet–wedge tree by cubic symmetry. Around each core $\langle 110 \rangle$ axis $\hat{\boldsymbol{u}}_{110}$, the signed pairwise rotation $\theta_{\langle 110 \rangle}$ minimizes deviation from 70.5288°, yielding deficit $\Delta\theta = \theta_{\langle 110 \rangle} - 70.5288°$. Uncertainties combine a 20-draw tilt bootstrap ($64^3$, resampling 27 tilts with replacement and ±0.5° re-initializations, 95% percentile confidence intervals) and disjoint 14-even/13-odd split-half reconstructions ($\hat{\sigma}_{\mathrm{SH}} = |\theta_{\mathrm{even}} - \theta_{\mathrm{odd}}| / \sqrt{2}$ from the angles $\theta_{\mathrm{even}}$, $\theta_{\mathrm{odd}}$ of the two halves). Hypothesis controls re-initialize Stage 3B from equal five-way (+1.47°), equal outer-three (+2.45°), or seam-free (0° E|E, +3.68° T→E) rings. Intra-domain bending splits T1–T3 radially and all six E wedges tangentially for a 19-subdomain rigid refit. Twin-layer thicknesses are measured along core $\{111\}$ normals on $128^3$ maps; E|E seam planarity is fitted by SVD of shared face midpoints.

### Statistics and reproducibility

Linear-intensity raw-frame evaluations include every live in-support pattern: $n = 17,367$ (synthetic Cu $64^3$); 252,416 and 152,640 crystal voxels on $128^3$ α-Ti and Ni–W benchmarks (102–391 analytical boundary planes); $n = 48,325$–$51,570$ ($64^3$) and $196,139$–$196,236$ ($128^3$) on experimental Cu ($n = 55,240$–$212,871$ for 181-beam Bloch scoring; Supplementary Table 8); $n = 141,412$ ($128^3$, 8.44 nm), $n = 1,958,107$ (unbinned 240-nm main-text cut, 2.11 nm), and $n = 5,676,459$ (full 1.89-µm volume; Supplementary Note 11) on 316L steel; and $n = 21,930$ on archival Ni–W (Supplementary Note 9). Benchmarks report single reconstructions; skewed orientation and boundary-distance distributions use non-parametric medians, 5° fractions, Dice, and 90th percentiles, while ± calibration values denote fit standard deviations across rings or tilts.

### Use of large language models

Large language models assisted with software implementation, benchmarking, figure scripting, and manuscript drafting. They are not authors; all scientific specifications, numerical claims, figures, and conclusions were verified by the authors against computational records and raw experimental data, and the authors take full responsibility for the manuscript.

## Data availability

The synthetic Cu nanotetrahedron, hcp α-Ti lamella, and fcc Ni–W needle benchmarks, the raw experimental Cu nanotetrahedron and 316L stainless-steel needle tip 4D-STEM tilt series (binned stores are produced from them by the deposited scripts), and the reconstructed three-dimensional orientation volumes and result files supporting the findings of this study are deposited on Zenodo (DOIs 10.5281/zenodo.25408500, 10.5281/zenodo.25408502, 10.5281/zenodo.25408504 and 10.5281/zenodo.25408507). The records become public on publication. The archival Ni–W 4D-SPED dataset and published per-grain SIRT reference volumes are available from Das *et al.*[3] All extended numerical records, ablation tables, and three-dimensional supplementary movies are included in this article and its Supplementary Information files.

## Code availability

The ACOM tomography reconstruction framework is implemented in the open-source Python package `scatterem`, and will be available upon publication at https://github.com/scatterem/scatterem. The repository provides the differentiable column forward model, four-stage solver architecture, deterministic fundamental-zone voting, quasi-dynamical forward corrections, convex Noisy-OR presence tomography, isotropic Cauchy–Crofton graph cuts, cached Bloch-wave post-scoring, and validation diagnostics; a tagged Zenodo software release DOI will be archived prior to publication. Data-conversion, self-calibration, registration, evaluation, figure-generation, and rendering scripts will be provided in the accompanying manuscript repository.

## Acknowledgements

This work received funding from the European Research Council (ERC) under the Horizon Europe research and innovation program (grant agreement No. 101164581, project HyperScaleEM) and from the Deutsche Forschungsgemeinschaft (DFG, German

Research Foundation) through the Research Training Group GRK 3103 *CorMic: Korrelative Materialmikroskopie – Von nanostrukturierten funktionalen Filmen zu hierarchischen Funktionsmaterialien* (project number 537140136). The authors gratefully acknowledge the scientific support and HPC resources provided by the Erlangen National High Performance Computing Center (NHR@FAU) of the Friedrich-Alexander-Universität Erlangen-Nürnberg (FAU); the hardware is partially funded by the German Research Foundation (DFG). We acknowledge the Center for Nanoanalysis and Electron Microscopy (CENEM) microscopy facility, and thank S. Jeong and X. Ye for providing the Cu nanocrystal specimens, A. Hohenwarter (Montanuniversität Leoben) for providing the HPT-processed nanocrystalline 316L steel, and S. M. Das and C. H. Liebscher for making the archival Ni–W 4D-SPED dataset and SIRT volumes publicly available.

## Author contributions

H.S. and S.Y. contributed equally to this work. H.S. and P.M.P. conceived the algorithm, developed the ACOM tomography reconstruction modules, and designed the benchmarks. S.Y. acquired the experimental 316L steel 4D-STEM tomography tilt series and contributed to experimental data analysis. M.W. acquired the experimental Cu nanotetrahedron 4D-STEM tomography tilt series. B.P., J.S., and P.F. prepared the needle specimen by FIB lift-out from the nanocrystalline 316L steel and contributed metallurgical interpretation. N.P. and S.S. contributed to reconstruction software infrastructure, simulations, and analysis. B.A.Z., J.W., and E.S. contributed to experimental design, microscopy resources, funding acquisition, and supervision. P.M.P. supervised the project, executed the high-resolution validation benchmarks, and wrote the manuscript with input from all co-authors. All authors read and approved the final manuscript.

## Competing interests

All authors declare no financial or non-financial competing interests.

## References

1. Zhu, W. *et al.* Five-parameter grain boundary character distribution of gold nanoparticles based on three dimensional orientation mapping in the TEM. *Scripta Materialia* **214,** 114677 (2022).
2. He, Q. *et al.* 3D microscopy at the nanoscale reveals unexpected lattice rotations in deformed nickel. *Science* **382,** 1065–1069 (2023).
3. Das, S. M. *et al.* Correlating Grain Boundary Character and Composition in 3-Dimensions Using 4D-Scanning Precession Electron Diffraction and Atom Probe Tomography. *Small Methods* **9,** 2401650 (2025).
4. Rauch, E. F. & Véron, M. Automated crystal orientation and phase mapping in TEM. *Materials Characterization* **98,** 1–9 (2014).
5. Vincent, R. & Midgley, P. A. Double conical beam-rocking system for measurement of integrated electron diffraction intensities. *Ultramicroscopy* **53,** 271–282 (1994).
6. Midgley, P. A. & Eggeman, A. S. Precession electron diffraction—a topical review. *IUCrJ* **2,** 126–136 (2015).
7. Ophus, C. Four-dimensional scanning transmission electron microscopy (4D-STEM): From scanning nanodiffraction to ptychography and beyond. *Microscopy and Microanalysis* **25,** 563–582 (2019).
8. Cautaerts, N. *et al.* Free, flexible and fast: Orientation mapping using the multi-core and GPU-accelerated template matching capabilities in the python-based open source 4D-STEM analysis toolbox Pyxem. *Ultramicroscopy* **237,** 113517 (2022).
9. Ophus, C. *et al.* Automated crystal orientation mapping in py4DSTEM using sparse correlation matching. *Microscopy and Microanalysis* **28,** 390–403 (2022).
10. Valery, A., Rauch, E. F., Clément, L. & Lorut, F. Retrieving overlapping crystals information from TEM nano-beam electron diffraction patterns. *Journal of Microscopy* **268,** 208–218 (2017).
11. Kobler, A. & Kübel, C. Towards 3D crystal orientation reconstruction using automated crystal orientation mapping transmission electron microscopy (ACOM-TEM). *Beilstein Journal of Nanotechnology* **9,** 602–607 (2018).
12. Liu, H. H. *et al.* Three-dimensional orientation mapping in the transmission electron microscope. *Science* **332,** 833–834 (2011).
13. Cai, W. *et al.* Strain-induced lattice rotation and five-parameter grain boundary evolution in nanocrystalline Cu revealed by three-dimensional orientation mapping in the TEM. *IOP Conference Series: Materials Science and Engineering* **1350,** 12047 (2026).
14. Pennington, R. S., Broek, W. Van den & Koch, C. T. Third-dimension information retrieval from a single convergent-beam transmission electron diffraction pattern using an artificial neural network. *Physical Review B* **89,** 205409 (2014).
15. Eggeman, A. S., Krakow, R. & Midgley, P. A. Scanning precession electron tomography for three-dimensional nanoscale orientation imaging and crystallographic analysis. *Nature Communications* **6,** 7267 (2015).
16. Meng, Y. & Zuo, J.-M. Three-dimensional nanostructure determination from a large diffraction data set recorded using scanning electron nanodiffraction. *IUCrJ* **3,** 300–308 (2016).
17. Harrison, P. *et al.* Reconstructing dual-phase nanometer scale grains within a pearlitic steel tip in 3D through 4D-scanning precession electron diffraction tomography and automated crystal orientation mapping. *Ultramicroscopy* **238,** 113536 (2022).
18. Chen, X. *et al.* Secondary grain boundary dislocations alter segregation energy spectra. *Nature Communications* **16,** 8422 (2025).
19. Harrison, P. *et al.* Determination of five-parameter grain boundary characteristics in nanocrystalline Ni-W by scanning precession electron diffraction tomography. *Ultramicroscopy* **267,** 114038 (2024).
20. Poulsen, H. F. A six-dimensional approach to microtexture analysis. *Philosophical Magazine* **83,** 2761–2778 (2003).
21. Viganò, N., Ludwig, W. & Batenburg, K. J. Reconstruction of local orientation in grains using a discrete representation of orientation space. *Journal of Applied Crystallography* **47,** 1826–1840 (2014).
22. Viganò, N. & Ludwig, W. Advances in 6d diffraction contrast tomography. *Journal of Instrumentation* **13,** C04017 (2018).
23. Hayashi, Y., Hirose, Y. & Seno, Y. Polycrystal orientation mapping using scanning three-dimensional X-ray diffraction microscopy. *Journal of Applied Crystallography* **48,** 1094–1101 (2015).
24. Kim, J., Hayashi, Y. & Yabashi, M. The emergence of super-resolution beyond the probe size in scanning 3DXRD microscopy. *Journal of Synchrotron Radiation* **30,** 1108–1113 (2023).
25. Alpers, A., Poulsen, H. F., Knudsen, E. & Herman, G. T. A discrete tomography algorithm for improving the quality of three-dimensional X-ray diffraction grain maps. *Journal of Applied Crystallography* **39,** 582–588 (2006).
26. Rodek, L., Poulsen, H. F., Knudsen, E. & Herman, G. T. A stochastic algorithm for reconstruction of grain maps of moderately deformed specimens based on X-ray diffraction. *Journal of Applied Crystallography* **40,** 313–321 (2007).
27. Frewein, M. P. K. *et al.* Texture tomography, a versatile framework to study crystalline texture in 3D. *IUCrJ* **11,** 809–820 (2024).
28. Carlsen, M. *et al.* Texture tomography with high angular resolution utilizing sparsity. *Journal of Applied Crystallography* **58,** 484–494 (2025).
29. Cocke, C. K., Camacho, E., Gorske, S. F., Faber, K. T. & Bhattacharya, K. Physics-aware global Rietveld refinement for high-energy X-ray diffraction microscopy with application to reconstructing intragranular orientation and strain fields. https://arxiv.org/abs/2609.13619 (2026) doi:10.48550/arXiv.2609.13619.
30. Ophus, C., McCray, A. R. C., Varnavides, G. & Ribet, S. M. quantEM: Quantitative Electron Microscopy Analysis from Differentiable Physics to Neural Priors. https://arxiv.org/abs/2611.21903 (2026) doi:10.48550/arXiv.2611.21903.
31. Barnes, C. *et al.* 5D STEM for 6D Crystallography in Disordered Materials. *Microscopy and Microanalysis* **32,** ozag053.038 (2026).
32. Brandon, D. G. The structure of high-angle grain boundaries. *Acta Metallurgica* **14,** 1479–1484 (1966).
33. Mackenzie, J. K. Second paper on statistics associated with the random disorientation of cubes. *Biometrika* **45,** 229–240 (1958).
34. Jeong, S. *et al.* Kinetically Controlled Seed-Mediated Synthesis of Colloidal Copper Nanotetrahedra with Intricate Internal Structure. *Journal of the American Chemical Society* **147,** 37622–37633 (2025).
35. Palumbo, G. & Aust, K. T. Structure-dependence of intergranular corrosion in high purity nickel. *Acta Metallurgica et Materialia* **38,** 2343–2352 (1990).
36. Johnson, C. L. *et al.* Effects of elastic anisotropy on strain distributions in decahedral gold nanoparticles. *Nature Materials* **7,** 120–124 (2008).
37. Lin, O. *et al.* Size-dependent lattice pseudosymmetry for frustrated decahedral nanoparticles. https://arxiv.org/abs/2507.14781 (2025) doi:10.48550/arXiv.2507.14781.

38. Sun, Z. *et al.* Strain release by 3D atomic misfit in fivefold twinned icosahedral nanoparticles with amorphization and dislocations. *Nature Communications* **16,** 1595 (2025).
39. Hofmeister, H. Forty years study of fivefold twinned structures in small particles and thin films. *Crystal Research and Technology* **33,** 3–25 (1998).
40. Scheriau, S., Zhang, Z., Kleber, S. & Pippan, R. Deformation mechanisms of a modified 316L austenitic steel subjected to high pressure torsion. *Materials Science and Engineering: A* **528,** 2776–2786 (2011).
41. Renk, O., Hohenwarter, A. & Pippan, R. Cyclic Deformation Behavior of a 316L Austenitic Stainless Steel Processed by High Pressure Torsion. *Advanced Engineering Materials* **14,** 948–954 (2012).
42. Reed, B. W. *et al.* Experimental tests of stereological estimates of grain boundary populations. *Acta Materialia* **60,** 2999–3010 (2012).
43. Lind, J., Li, S. F. & Kumar, M. Twin related domains in 3D microstructures of conventionally processed and grain boundary engineered materials. *Acta Materialia* **114,** 43–53 (2016).
44. Gustavsen, I. M. Z. Advancing Scanning Precession Electron Diffraction-based Orientation Analysis via Hardware Improvements and Tailored Open-Source Data Processing. (Master's thesis, Norwegian University of Science and Technology (NTNU), Trondheim, Norway, 2026).
45. Eggeman, A., White, T. & Midgley, P. Is precession electron diffraction kinematical? Part II: A practical method to determine the optimum precession angle. *Ultramicroscopy* **110,** 771–777 (2010).
46. Zeltmann, S. E. *et al.* Uncovering polar vortex structures by inversion of multiple scattering with a stacked Bloch wave model. *Ultramicroscopy* **250,** 113732 (2023).
47. Cleverley, A. & Beanland, R. Modelling fine-sliced three dimensional electron diffraction data with dynamical Bloch-wave simulations. *IUCrJ* **10,** 118–130 (2023).
48. Renk, O., Hohenwarter, A., Gammer, C., Eckert, J. & Pippan, R. Achieving 1 GPa fatigue strength in nanocrystalline 316L steel through recovery annealing. *Scripta Materialia* **217,** 114773 (2022).
49. Hohenwarter, A., Bachmaier, A., Gludovatz, B., Scheriau, S. & Pippan, R. Technical parameters affecting grain refinement by high pressure torsion. *International Journal of Materials Research* **100,** 1653–1661 (2009).
50. Gubicza, J. *et al.* Microstructure, phase composition and hardness evolution in 316L stainless steel processed by high-pressure torsion. *Materials Science and Engineering: A* **657,** 215–223 (2016).
51. Angel, T. Formation of martensite in austenitic stainless steels. *Journal of the Iron and Steel Institute* **177,** 165–174 (1954).
52. Williams, D. B. & Carter, C. B. *Transmission Electron Microscopy: A Textbook for Materials Science*. (Springer, New York, 2009). doi:10.1007/978-0-387-76501-3.
53. Lobato, I. & Van Dyck, D. An accurate parameterization for scattering factors, electron densities and electrostatic potentials for neutral atoms that obey all physical constraints. *Acta Crystallographica Section A* **70,** 636–649 (2014).
54. Hirsch, P. B., Howie, A., Nicholson, R. B., Pashley, D. W. & Whelan, M. J. *Electron Microscopy of Thin Crystals*. (Butterworths, London, 1965).
55. Scott, M. C. *et al.* Electron tomography at 2.4-ångström resolution. *Nature* **483,** 444–447 (2012).
56. Alexa, M. Super-Fibonacci Spirals: Fast, Low-Discrepancy Sampling of SO(3). in *2022 IEEE/CVF Conference on Computer Vision and Pattern Recognition (CVPR)* 8281–8290 (2022). doi:10.1109/CVPR52688.2022.00811.
57. Siddon, R. L. Fast calculation of the exact radiological path for a three-dimensional CT array. *Medical Physics* **12,** 252–255 (1985).
58. Beck, A. & Teboulle, M. A Fast Iterative Shrinkage-Thresholding Algorithm for Linear Inverse Problems. *SIAM Journal on Imaging Sciences* **2,** 183–202 (2009).
59. O'Donoghue, B. & Candès, E. Adaptive Restart for Accelerated Gradient Schemes. *Foundations of Computational Mathematics* **15,** 715–732 (2015).
60. Boykov, Y. & Kolmogorov, V. Computing geodesics and minimal surfaces via graph cuts. in *Proceedings Ninth IEEE International Conference on Computer Vision (ICCV)* vol. 1 26–33 (2003).
61. Boykov, Y., Veksler, O. & Zabih, R. Fast approximate energy minimization via graph cuts. *IEEE Transactions on Pattern Analysis and Machine Intelligence* **23,** 1222–1239 (2001).
62. Bucsek, A. *et al.* Three-dimensional in situ characterization of phase transformation induced austenite grain refinement in nickel-titanium. *Scripta Materialia* **162,** 361–366 (2019).
63. Pelz, P. M. *et al.* Simultaneous Successive Twinning Captured by Atomic Electron Tomography. *ACS Nano* **16,** 588–596 (2022).
64. Kuhn, H. W. The Hungarian method for the assignment problem. *Naval Research Logistics Quarterly* **2,** 83–97 (1955).

**Extended Data Table 1 | Dense multi-grain overlap benchmarks on hcp α-Ti ($6/mmm$, 70 domains, $\pm 60°$ FIB lamella) and fcc Ni–W ($m\bar{3}m$, 75 domains, $-85°$ to $+90°$ tapered APT needle).**

| Benchmark ($128^3$-voxel grid, 300 kV) | Method | Domains[a] | Med. err. | Within 5° (all / asg.) | Buried grains | Twins[b] | 3D plane err. (all / twin)[c] |
| --- | --- | --- | --- | --- | --- | --- | --- |
| α-Ti lamella (Kin., 0.13°) | 2D-ACOM + SIRT (top-1) | 279 (66/0/213) | 2.19° | 73.8 / 73.8% | 2/2 (68.2%) | 6/6 (66.7%) | 29.4 / 29.5° |
| α-Ti lamella (Kin., 0.13°) | 2D-ACOM + SIRT (Oracle) | 70 (70/0/0) | 0.000° | 82.2 / 82.2% | 2/2 (73.1%) | 5/6 (63.9%) | 34.7 / 27.8° |
| α-Ti lamella (Kin., 0.13°) | **ACOM tomography (rigid, slab)** | **81 (70/0/11)** | **0.165°** | **92.6 / 92.6%** | **2/2 (90.7%)** | **6/6 (88.1%)** | **5.8 / 7.6°** |
| α-Ti lamella (Bloch, 1.0°) | 2D-ACOM + SIRT (top-1) | 332 (52/0/280) | 4.26° | 57.0 / 57.0% | 1/2 (57.2%) | 5/6 (70.9%) | 10.2 / 13.3° |
| α-Ti lamella (Bloch, 1.0°) | 2D-ACOM + SIRT (Oracle) | 70 (70/0/0) | 0.000° | 89.2 / 89.2% | 2/2 (73.6%) | 5/6 (81.6%) | 11.2 / 18.7° |
| α-Ti lamella (Bloch, 1.0°) | **ACOM tomography (rigid, slab)** | **70 (70/0/0)** | **0.306°** | **95.2 / 95.2%** | **2/2 (92.9%)** | **6/6 (92.9%)** | **3.10 / 3.99°** |
| Ni–W needle (Kin., 0.13°) | 2D-ACOM + SIRT (top-1) | 203 (69/1/133) | 2.18° | 77.8 / 79.6% | 9/10 (67.3%) | 6/7 (55.5%) | 10.6 / 10.3° |
| Ni–W needle (Kin., 0.13°) | 2D-ACOM + SIRT (Oracle) | 75 (75/0/0) | 0.000° | 82.9 / 84.8% | 10/10 (78.8%) | 6/7 (61.5%) | 12.4 / 13.1° |
| Ni–W needle (Kin., 0.13°) | **ACOM tomography (full, unif.)** | **75 (75/0/0)** | **0.121°** | **85.9 / 88.1%** | **10/10 (84.1%)** | **7/7 (75.8%)** | **3.68 / 3.66°** |
| Ni–W needle (Bloch, 1.0°) | 2D-ACOM + SIRT (top-1) | 196 (60/1/135) | 3.59° | 69.0 / 70.4% | 7/10 (65.0%) | 3/7 (38.7%) | **4.21 / 2.77°** |
| Ni–W needle (Bloch, 1.0°) | 2D-ACOM + SIRT (Oracle) | 75 (75/0/0) | 0.000° | 84.7 / 86.4% | 10/10 (84.1%) | 7/7 (72.1%) | 3.84 / 5.07° |
| Ni–W needle (Bloch, 1.0°) | **ACOM tomography (polish)** | **75 (75/0/0)** | **0.268°** | **84.0 / 85.7%** | **10/10 (85.3%)** | **7/7 (77.0%)** | 4.53 / 6.07° |

The better of the two blind methods is shown in bold (Oracle receives exact ground-truth orientations). 2D-ACOM + SIRT reconstructs each tracked grain from virtual dark-field projections with one setting for all benchmarks (Methods). Both methods share identical Stage 1 shifts and supports. ACOM tomography is shown with the Stage 3B preset used for each benchmark (rigid domain rotations; polish, with coupled interface-slab passes; full, with one boundary re-vote sweep; slab, with slab-envelope clipping; Supplementary Note 10); all presets and the internal LCR baselines are in Supplementary Table 5. Kin., kinematic diffraction averaged over a 0.13° convergence cone; Bloch, dynamical Bloch-wave diffraction with 1.0° precession; Med. err., median orientation error; asg., assigned in-support voxels; unif., equal Potts weights. [a]Total assigned domains and (recovered / split / stray) counts relative to ground truth (70 for α-Ti, 75 for Ni–W). [b]Grains reaching $\geq 50\%$ voxel recovery and pooled twin voxel recovery: six $\{10\bar{1}2\}$ extension twins in α-Ti and seven $\Sigma 3$ twins in Ni–W (*unif.*, equal Potts weights). [c]Median 3D boundary-plane normal error against exact analytical Voronoi bisectors and twin habit planes ($128^3$ voxelization floor: 0.39° on α-Ti, 0.59° on Ni–W; random planes: 60.0°), on the boundaries between matched grains.